\IfFileExists{jfm.cls}{\documentclass[lineno]{jfm}}{\documentclass[lineno]{jfm-preview}}
\usepackage{graphicx}
\IfFileExists{newtxtext.sty}{\usepackage{newtxtext}}{}
\IfFileExists{newtxmath.sty}{\usepackage{newtxmath}}{}
\usepackage{amsmath,amssymb,bm}
\usepackage{booktabs}
\usepackage{natbib}
\IfFileExists{jfm.bst}{}{\setcitestyle{round,aysep={},yysep={,}}}
\usepackage[colorlinks=true,allcolors=blue]{hyperref}

\makeatletter
\@ifundefined{lemma}{\newtheorem{lemma}{Lemma}[section]}{}
\@ifundefined{proposition}{\newtheorem{proposition}[lemma]{Proposition}}{}
\@ifundefined{theorem}{\newtheorem{theorem}[lemma]{Theorem}}{}
\@ifundefined{corollary}{}{}
\@ifundefined{remark}{}{}
\@ifundefined{proof}{\newenvironment{proof}{\par\noindent\textit{Proof.}\ }{\hfill$\square$\par\medskip}}{}
\makeatother

\providecommand{\mathsfbi}[1]{\boldsymbol{\mathsf{#1}}}
\providecommand{\Dm}{\mathsfbi{D}}
\providecommand{\Ss}{\boldsymbol{S}}
\providecommand{\Wi}{\mathrm{Wi}}
\providecommand{\Rey}{\mathrm{Re}}
\providecommand{\gd}{\dot\gamma}
\providecommand{\dd}{\,\mathrm{d}}
\providecommand{\diver}{\boldsymbol{\nabla}\boldsymbol{\cdot}}
\providecommand{\norm}[1]{\lVert #1\rVert}
\providecommand{\abs}[1]{\lvert #1\rvert}
\providecommand{\R}{\mathbb{R}}
\providecommand{\T}{\mathbb{T}}
\providecommand{\Sym}{\mathbb{R}^{3\times 3}_{\mathrm{sym}}}

\shorttitle{Navier--Stokes singularities and the Maxwell relaxation time}
\shortauthor{R. Mishra}

\title{Where Navier--Stokes singularities live, and a minimal relaxation-time correction that removes them}

\author{Rishabh Mishra\aff{1}\corresp{\email{rishabh.mishra@cnrs.fr, rishabh.mishra@ifremer.fr}}}

\affiliation{\aff{1}IFREMER, CNRS, IRD, Université de Brest, Laboratoire d'Océanographie Physique et Spatiale, IUEM, Brest, France}

\begin{document}

\maketitle

\begin{abstract}
A recent announcement by OpenAI asserts that the three-dimensional Navier--Stokes equations with a smooth force develop a velocity singularity in finite time. We locate such singularities in terms of the material scales of the fluid. Classical criteria imply that an unforced singularity drives the local Weissenberg number $\Wi=\tau_M\gd$, the shear rate $\gd$ times the Maxwell relaxation time $\tau_M$, beyond every bound, and that in its last relaxation time the flow reaches the speed of sound and the molecular scale; the announced self-similar profile behaves alike. We then derive the constitutive corrections whose only new parameter is $\tau_M$. The exact viscosity function of a sheared dilute gas shows that kinetic theory supplies only a Weissenberg-number expansion, convergent for $\Wi<0.47$. Classifying the admissible quadratic corrections, we find that the simplest is Ladyzhenskaya's model with viscosity $\nu(1+\tau_M^2\gd^2)$, whose global regularity is classical; a variant has the kinetic sign. Both reproduce regular Navier--Stokes flows up to errors proportional to the squared maximal Weissenberg number, and they alter the stresses of the announced profile only within about one relaxation time of its singular time. In a dyadic cascade model and a supercritical fractal Burgers equation that blow up without correction, the corrected solutions saturate at Weissenberg numbers of order one to ten, with resolution-independent peaks; in the Taylor--Green vortex the difference from Navier--Stokes is about $11\,\tau^2$ in flow units.
\end{abstract}


\section{Introduction}\label{sec:intro}

The motion of an incompressible Newtonian fluid of constant density is mathematically modelled by the Navier--Stokes equations
\begin{equation}\label{eq:NS}
\frac{\partial\boldsymbol u}{\partial t}+(\boldsymbol u\boldsymbol{\cdot}\boldsymbol\nabla)\boldsymbol u+\boldsymbol\nabla p=\nu\nabla^2\boldsymbol u+\boldsymbol f,\qquad\diver\boldsymbol u=0,
\end{equation}
where $\boldsymbol u$ is the velocity, $p$ the kinematic pressure, $\nu$ the kinematic viscosity and $\boldsymbol f$ a body force per unit mass. Whether smooth solutions of \eqref{eq:NS} in three dimensions remain smooth for all time is one of the Millennium Prize Problems \citep{Fefferman2006}. On 8 September 2026 \citet{OpenAI2026} announced a construction, for every $\nu>0$, of a smooth force of rapid decay and a smooth solution of \eqref{eq:NS} with finite energy, starting from rest, whose velocity becomes unbounded in finite time. A reconstruction of the profile part of the construction has been given by \citet{LeiRen2026}: the leading-order flow is a swirling vortex that contracts radially and stretches axially, described by anisotropic self-similar profiles. The result continues a line of work on forced blow-up for Euler-type and hypodissipative equations \citep{Cordoba2024}, and on blow-up for model equations that retain the energy identity of \eqref{eq:NS} \citep{KatzPavlovic2005,Cheskidov2008,Tao2016}. It has not yet been through independent refereeing; nothing in the present paper depends on its correctness.

The Newtonian stress $2\nu\Dm$, with $\Dm=\frac12(\boldsymbol\nabla\boldsymbol u+\boldsymbol\nabla\boldsymbol u^{\mathsf T})$ the rate-of-strain tensor, is the leading term of an expansion in the Weissenberg number
\begin{equation}\label{eq:Wi}
\Wi=\tau_M\gd,\qquad \gd=\sqrt{2\,\Dm:\Dm},
\end{equation}
where $\tau_M$ is the Maxwell relaxation time of the fluid, the time over which its shear stress relaxes: $\tau_M=\mu/p$ for a dilute gas at pressure $p$ and $\tau_M=\mu/G_\infty$ for a liquid with dynamic viscosity $\mu$ and high-frequency shear modulus $G_\infty$. In every flow of engineering or geophysical interest $\Wi$ is tiny, below $10^{-3}$, which is one reason for the success of \eqref{eq:NS}. That \eqref{eq:NS} may lose validity at the smallest scales of a flow is not a new idea: \citet{Bandak2022} have argued that thermal fluctuations, absent from \eqref{eq:NS}, become important already near the Kolmogorov length of turbulence. Here we ask a complementary, constitutive question, and answer it quantitatively for singular solutions.

Many modifications of \eqref{eq:NS} with globally regular solutions are known: hyperviscosity \citep{Lions1969}, the shear-dependent viscosities of \citet{Ladyzhenskaya1967,Ladyzhenskaya1969} and of the Smagorinsky model \citep{Smagorinsky1963}, the $\alpha$-models \citep{Foias2002}, the Navier--Stokes--Voigt system \citep{Cao2006} and multipolar fluids \citep{NecasSilhavy1991}. Ladyzhenskaya's system, in which the viscosity grows with the shear rate, has an established theory of global existence and uniqueness \citep{Ladyzhenskaya1967,Ladyzhenskaya1969,DuGunzburger1991,Malek1996,Bulicek2010}. Such modifications are usually introduced as mathematical or subgrid-scale devices, with coefficients that are not material properties.

The contributions of this paper are physical and quantitative, and rest on those classical theorems, which we cite rather than reprove.
\begin{enumerate}
\item[(i)] We locate Navier--Stokes singularities in terms of the material scales of the fluid (\S\,\ref{sec:where}): an unforced singularity drives $\Wi$ beyond every bound, and in its last relaxation time the velocity reaches the isothermal sound speed and the viscous length the mean free path; the announced profile enters the regime $\Wi\gtrsim1$ only within about one relaxation time of its singular time (\S\,\ref{sec:announced}).
\item[(ii)] We determine the constitutive corrections whose only new parameter is $\tau_M$ (\S\,\ref{sec:derivation}), use the exact kinetic theory of a sheared gas to show that no correction is fixed by molecular physics at $\Wi\gtrsim1$, and classify the admissible quadratic corrections (lemma~\ref{lem:quadratic}). The simplest is Ladyzhenskaya's system with its coefficient fixed by $\tau_M$; a second has the shear-thinning sign of kinetic theory.
\item[(iii)] We give explicit estimates, in terms of $\Wi$, of how much the correction changes regular flows (\S\,\ref{sec:properties}), and show that the vanishing-relaxation-time limit retains the Newtonian energy inequality also for the kinetic-sign variant, whose viscosity dips below its Newtonian value.
\item[(iv)] We demonstrate numerically (\S\,\ref{sec:numerics}) that the correction arrests singular growth in two model problems that blow up without it, at Weissenberg numbers of order one to ten and with resolution-independent peaks, and that it changes a regular three-dimensional flow by an amount proportional to $\tau^2$ with a constant of order ten.
\end{enumerate}
Section~\ref{sec:discussion} discusses the physical status of the correction and \S\,\ref{sec:conclusions} concludes. Appendix~\ref{app:bgk} summarises the kinetic theory, appendix~\ref{app:proofs} proves the new statements, and appendix~\ref{app:methods} describes the numerical methods.

\section{Where Navier--Stokes singularities live}\label{sec:where}

\subsection{Singularities drive the Weissenberg number to infinity}
Two classical facts locate a singularity of \eqref{eq:NS} in the $(\gd,\abs{\boldsymbol u})$ plane. Let $\boldsymbol u$ be a smooth solution of \eqref{eq:NS} on $\mathbb R^3$ with $\boldsymbol f=0$ and finite-energy initial data, defined on a maximal interval $[0,T^*)$ with $T^*<\infty$.
\begin{enumerate}
\item[(a)] \emph{Velocity.} \citet{Leray1934} proved that there is a universal constant $c_0>0$ with
\begin{equation}\label{eq:leray}
\max_{\boldsymbol x}\abs{\boldsymbol u(\boldsymbol x,t)}\ge c_0\sqrt{\frac{\nu}{T^*-t}}\qquad(0\le t<T^*);
\end{equation}
see also \citet{Robinson2016}.
\item[(b)] \emph{Strain.} By the criterion of \citet{Kozono2000}, the solution can be continued beyond $T^*$ if the vorticity satisfies $\int_0^{T^*}\norm{\boldsymbol\omega(t)}_{BMO}\dd t<\infty$. For divergence-free fields every component of $\boldsymbol\nabla\boldsymbol u$, and hence of $\boldsymbol\omega$, is a combination of Riesz transforms of components of $\Dm$, and Riesz transforms map bounded functions into $BMO$ \citep{Stein1970}; hence $\norm{\boldsymbol\omega}_{BMO}\le C\max_{\boldsymbol x}\abs{\Dm}$, and
\begin{equation}\label{eq:strain-blowup}
\int_0^{T^*}\max_{\boldsymbol x}\abs{\Dm(\boldsymbol x,t)}\dd t=\infty .
\end{equation}
In particular $\max_{\boldsymbol x}\Wi=\tau_M\max_{\boldsymbol x}\gd$ is unbounded on every interval $(T^*-\delta,T^*)$, however small $\tau_M$ is.
\end{enumerate}
For the forced construction of \citet{OpenAI2026} the same conclusion follows directly from the self-similar profile (\S\,\ref{sec:announced}).

\subsection{The molecular length and speed}
The relaxation time and the viscosity define a length and a speed,
\begin{equation}\label{eq:star}
\ell_*=\sqrt{\nu\tau_M},\qquad u_*=\sqrt{\nu/\tau_M}.
\end{equation}
For a dilute gas, $\tau_M=\mu/p$ gives $u_*^2=p/\rho$, the square of the isothermal sound speed. By \eqref{eq:leray}, one relaxation time before the singularity, at $t=T^*-c_0^2\tau_M$, the maximal speed is at least $u_*$ and the viscous length $\sqrt{\nu(T^*-t)}$ equals $c_0\ell_*$. Table~\ref{tab:scales} gives these scales for air and water: in the last relaxation time before an unforced Navier--Stokes singularity, speeds are of the order of the speed of sound and lengths of the order of the mean free path (air) or of a few molecular diameters (water). The continuum, incompressibility and Newtonian hypotheses on which \eqref{eq:NS} rests fail there together, so a singularity of \eqref{eq:NS} is a statement about the equations outside their domain of validity.

\begin{table}
\centering\small
\begin{tabular}{lccccc}
\toprule
Fluid & $\nu$ (m$^2$\,s$^{-1}$) & $\tau_M$ (s) & $\ell_*$ & $u_*$ (m\,s$^{-1}$) & Reference scale\\
\midrule
Air & $1.50\times10^{-5}$ & $1.8\times10^{-10}$ & $52$\,nm & $290$ & mean free path $68$\,nm\\
Water & $1.00\times10^{-6}$ & $\approx10^{-12}$ & $\approx1$\,nm & $\approx1000$ & sound speed $1480$\,m\,s$^{-1}$\\
\bottomrule
\end{tabular}
\caption{Material scales at $20\,^\circ$C (air at $1$\,atm). For air $\tau_M=\mu/p$ and $u_*=\sqrt{p/\rho}$ is the isothermal sound speed; for water $\tau_M=\mu/G_\infty$ with $G_\infty\approx1$\,GPa, an order-of-magnitude value consistent with picosecond shear relaxation \citep{HansenMcDonald2013}.}
\label{tab:scales}
\end{table}

\subsection{An effective Reynolds number}\label{sec:reff}
The following elementary bound explains how a strain-dependent viscosity stops the transfer of energy to small scales. Consider an eddy of size $\ell$ and velocity difference $\delta u$, and suppose that the viscosity at the shear rate $\delta u/\ell$ is $\nu(1+\tau^2\delta u^2/\ell^2)$, as for the corrected equations derived in \S\,\ref{sec:derivation}. Its effective Reynolds number is
\begin{equation}\label{eq:reff}
\Rey_{\rm eff}=\frac{\delta u\,\ell}{\nu(1+\tau^2\delta u^2/\ell^2)}=\Bigl(\frac{\ell}{\ell_*}\Bigr)^2\frac{x}{1+x^2}\le\frac12\Bigl(\frac{\ell}{\ell_*}\Bigr)^2,\qquad x=\frac{\tau\,\delta u}{\ell},
\end{equation}
with equality if and only if $x=1$; the second form follows by writing $\delta u=x\ell/\tau$, and the bound from $(1-x)^2\ge0$. For the Navier--Stokes equations $\delta u\,\ell/\nu$ grows without bound as the eddy intensifies, and singularity formation exploits precisely this. With the corrected viscosity an eddy smaller than $\ell_*$ has $\Rey_{\rm eff}<\frac12$ however intense it is (figure~\ref{fig:reynolds}\,$a$). The estimate treats one scale at a time and is only heuristic; \S\,\ref{sec:properties} gives the rigorous statement.

\subsection{Scaling}
Equations \eqref{eq:NS} are invariant under $\boldsymbol u_\lambda(\boldsymbol x,t)=\lambda\boldsymbol u(\lambda\boldsymbol x,\lambda^2t)$, the symmetry that self-similar blow-up profiles exploit. A relaxation time breaks it: if $\boldsymbol u$ solves the corrected equations with relaxation time $\lambda^2\tau$, then $\boldsymbol u_\lambda$ solves them with relaxation time $\tau$ (with the force rescaled accordingly), because $\Dm$ scales like $\lambda^2$. A structure concentrating at scale $\ell=1/\lambda\to0$ therefore sees, in its own rescaled variables, the relaxation time $\tau/\ell^2\to\infty$. The correction dominates exactly at the scales at which a singularity would form and is invisible at the scales of the flow.

\subsection{Size of the correction in real flows}
\begin{figure}
\centerline{\includegraphics[width=\textwidth]{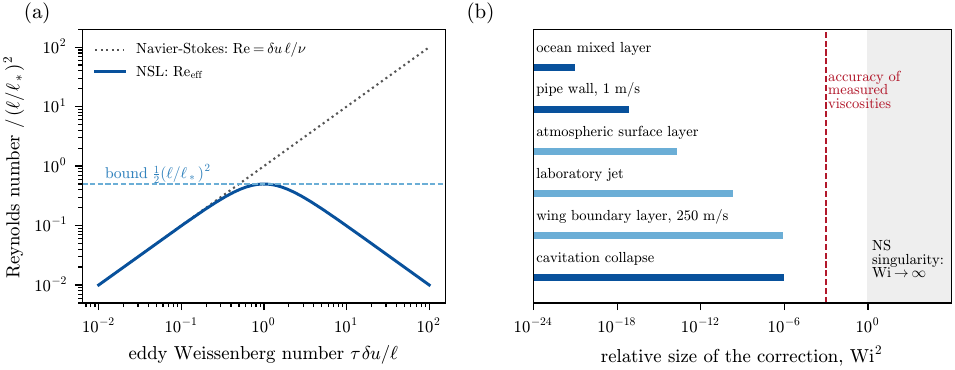}}
\caption{($a$) Effective Reynolds number \eqref{eq:reff} of an eddy of size $\ell$ against its Weissenberg number $\tau\delta u/\ell$: unbounded for the Navier--Stokes equations, bounded by $\frac12(\ell/\ell_*)^2$ with the corrected viscosity. ($b$) Relative size $\Wi^2$ of the correction in representative flows (dark bars: water; light bars: air), compared with the accuracy of measured viscosities (dashed line) and with the regime $\Wi\gtrsim1$ that the singularities of \S\,\ref{sec:where} must enter (shaded).}
\label{fig:reynolds}
\end{figure}

For the corrected equations of \S\,\ref{sec:derivation}, the relative change of the stress in simple shear is $\Wi^2$. Figure~\ref{fig:reynolds}($b$) shows $\Wi^2$ for representative flows, estimated from peak strain rates: $30$ times the Kolmogorov rate $\sqrt{\epsilon/\nu}$ for turbulence with dissipation rate $\epsilon$, and $u_\tau^2/\nu$ at walls with friction velocity $u_\tau$. The largest values, in a wing boundary layer at $250$\,m\,s$^{-1}$ and in the final stage of a cavitation-bubble collapse, are of order $10^{-6}$, three orders of magnitude below the accuracy with which viscosities are measured, and in both cases compressibility modifies \eqref{eq:NS} at a far larger level.

\section{Derivation of the corrected equations}\label{sec:derivation}

We determine the corrections of the Newtonian constitutive law whose only new parameter is the relaxation time, making every modelling hypothesis explicit. The steps of \S\S\,\ref{sec:balance}--\ref{sec:dimensional} are standard continuum mechanics \citep{TruesdellNoll2004}; the kinetic constraints and the admissibility analysis of \S\S\,\ref{sec:kinetic}--\ref{sec:corrected} are the new part. Throughout, $\mathsfbi L=\boldsymbol\nabla\boldsymbol u$ is the velocity gradient, with components $L_{ij}=\partial u_i/\partial x_j$, $\Dm=\frac12(\mathsfbi L+\mathsfbi L^{\mathsf T})$ its symmetric part and $\mathsfbi W=\frac12(\mathsfbi L-\mathsfbi L^{\mathsf T})$ its antisymmetric part; $\mathsfbi A:\mathsfbi B=A_{ij}B_{ij}$ (summation over repeated indices) and $\abs{\mathsfbi A}=(\mathsfbi A:\mathsfbi A)^{1/2}$.

\subsection{Balance laws}\label{sec:balance}
For a fluid of constant density $\rho$, conservation of mass reduces to $\diver\boldsymbol u=0$, and the balance of linear momentum reads $\rho(\partial_t\boldsymbol u+(\boldsymbol u\boldsymbol\cdot\boldsymbol\nabla)\boldsymbol u)=\diver\mathsfbi T+\rho\boldsymbol f$ with Cauchy stress $\mathsfbi T$, which is symmetric by the balance of angular momentum. Incompressibility determines the stress only up to an indeterminate pressure, $\mathsfbi T=-\pi\mathsfbi I+\rho\Ss$, where $\pi$ is the Lagrange multiplier of the constraint and $\rho\Ss$ the constitutively determined extra stress. With $p=\pi/\rho$,
\begin{equation}\label{eq:momentum}
\frac{\partial\boldsymbol u}{\partial t}+(\boldsymbol u\boldsymbol\cdot\boldsymbol\nabla)\boldsymbol u+\boldsymbol\nabla p=\diver\Ss+\boldsymbol f,\qquad\diver\boldsymbol u=0,\qquad\Ss=\Ss^{\mathsf T}.
\end{equation}
Taking the scalar product with $\boldsymbol u$ and using $\diver\boldsymbol u=0$ and the symmetry of $\Ss$ gives the mechanical energy balance
\begin{equation}\label{eq:local-energy}
\frac{\partial}{\partial t}\frac{\abs{\boldsymbol u}^2}{2}+\diver\Bigl[\Bigl(\frac{\abs{\boldsymbol u}^2}{2}+p\Bigr)\boldsymbol u-\Ss\boldsymbol u\Bigr]=-\Ss:\Dm+\boldsymbol f\boldsymbol\cdot\boldsymbol u ,
\end{equation}
because $\boldsymbol u\boldsymbol\cdot(\boldsymbol u\boldsymbol\cdot\boldsymbol\nabla)\boldsymbol u=\diver(\boldsymbol u\abs{\boldsymbol u}^2/2)$, $\boldsymbol u\boldsymbol\cdot\boldsymbol\nabla p=\diver(p\boldsymbol u)$ and $\boldsymbol u\boldsymbol\cdot(\diver\Ss)=\diver(\Ss\boldsymbol u)-\Ss:\Dm$. The term $\Ss:\Dm$ is the rate of dissipation per unit mass; for an isothermal fluid whose free energy does not depend on the rate of deformation, the second law requires $\Ss:\Dm\ge0$ for every motion.

\subsection{Constitutive hypotheses}
We make six hypotheses on the extra stress.
\begin{enumerate}
\item[(C1)] \emph{Local, instantaneous response}: $\Ss(\boldsymbol x,t)=\widehat{\Ss}(\mathsfbi L(\boldsymbol x,t))$ for a continuous function $\widehat{\Ss}$ with symmetric values.
\item[(C2)] \emph{Material frame indifference}: the stress transforms objectively under every change of observer $\boldsymbol x^*=\mathsfbi Q(t)\boldsymbol x+\boldsymbol c(t)$ with $\mathsfbi Q(t)$ orthogonal.
\item[(C3)] \emph{Dissipation potential}: the deviatoric stress is the gradient of a convex $C^1$ function $\Phi\ge0$ of the traceless symmetric tensor $\mathsfbi D$, with $\Phi(\boldsymbol 0)=0$.
\item[(C4)] \emph{Second invariant}: $\Phi$ depends on $\mathsfbi D$ only through $\abs{\mathsfbi D}^2$.
\item[(C5)] \emph{Material constants}: at a given thermodynamic state the stress depends only on $\Dm$, on $\nu$ and on the Maxwell time $\tau_M$.
\item[(C6)] \emph{Newtonian limit}: for slow deformations the fluid is Newtonian with viscosity $\nu$.
\end{enumerate}
Hypothesis (C1) defines generalised Newtonian fluids and excludes memory; its consequences are discussed in \S\,\ref{sec:neglected}. (C3) is the thermodynamic principle that the stress derives from a convex dissipation potential (Onsager reciprocity, or the principle of maximal rate of entropy production; \citealt{RajagopalSrinivasa2004}); together with $\Phi\ge0=\Phi(\boldsymbol 0)$ it implies the second law, because convexity gives $(\partial\Phi/\partial\mathsfbi D):\mathsfbi D\ge\Phi(\mathsfbi D)-\Phi(\boldsymbol 0)\ge0$. (C4) neglects the dependence on the third invariant $\det\mathsfbi D$. Such a dependence would add a stress proportional to the traceless part $\mathsfbi D^2-\frac13\abs{\mathsfbi D}^2\mathsfbi I$ of $\partial(\det\mathsfbi D)/\partial\mathsfbi D$, which is diagonal in simple shear; (C4) therefore leaves the shear stress, and the viscosity function introduced below, unchanged, and excludes only normal-stress differences of this origin. (C5) identifies $\tau_M$ as the only intrinsic time of a simple fluid.

\subsection{Frame indifference}
Under a change of observer $\mathsfbi L^*=\mathsfbi Q\mathsfbi L\mathsfbi Q^{\mathsf T}+\dot{\mathsfbi Q}\mathsfbi Q^{\mathsf T}$, and objectivity requires $\widehat{\Ss}(\mathsfbi L^*)=\mathsfbi Q\widehat{\Ss}(\mathsfbi L)\mathsfbi Q^{\mathsf T}$. Choosing $\mathsfbi Q(t)=\exp(-(t-t_0)\mathsfbi W)$, which is orthogonal with $\mathsfbi Q(t_0)=\mathsfbi I$ and $\dot{\mathsfbi Q}(t_0)=-\mathsfbi W$, gives $\mathsfbi L^*=\mathsfbi D$ at $t=t_0$, so the stress depends on $\mathsfbi L$ only through $\mathsfbi D$; constant rotations then show that it is an isotropic function of $\mathsfbi D$ \citep{TruesdellNoll2004}. By the representation theorem for isotropic tensor functions \citep{RivlinEricksen1955,TruesdellNoll2004}, $\widetilde{\Ss}(\mathsfbi D)=\phi_0\mathsfbi I+\phi_1\mathsfbi D+\phi_2\mathsfbi D^2$ with coefficients depending on the invariants of $\mathsfbi D$. An isotropic part $\psi\mathsfbi I$ contributes $\boldsymbol\nabla\psi$ to \eqref{eq:momentum} and is absorbed into the pressure, so only the deviatoric part matters; by (C3)--(C4) it equals $\partial\Phi/\partial\mathsfbi D$ with $\Phi(\mathsfbi D)=\Psi(\abs{\mathsfbi D}^2)$. Since $\partial\abs{\mathsfbi D}^2/\partial\mathsfbi D=2\mathsfbi D$,
\begin{equation}\label{eq:S-Psi}
\Ss=2\Psi'\bigl(\abs{\Dm}^2\bigr)\,\Dm ,
\end{equation}
which is traceless because $\operatorname{tr}\Dm=\diver\boldsymbol u=0$. The term in $\mathsfbi D^2$ allowed by isotropy is excluded by (C4); it would produce normal-stress effects, discussed in \S\,\ref{sec:neglected}.

\subsection{Dimensional analysis}\label{sec:dimensional}
The potential $\Phi$ is a dissipation rate per unit mass, of dimension m$^2$\,s$^{-3}$. By (C5), $\Psi$ is a function of $s=\abs{\Dm}^2$ (dimension s$^{-2}$) and of the constants $\nu$ (m$^2$\,s$^{-1}$) and $\tau=\tau_M$ (s). These involve two independent dimensions, so by the Buckingham $\Pi$ theorem there are two dimensionless groups, $\Psi\tau^2/\nu$ and $\tau^2s$, related by a dimensionless function. We write it as
\begin{equation}\label{eq:Psi-G}
\Psi(s)=\frac{\nu}{2\tau^2}\,G(2\tau^2s),\qquad G(0)=0,
\end{equation}
the normalisation $G(0)=0$ expressing $\Phi(\boldsymbol 0)=0$. With $g=G'$, $2\Psi'(s)=2\cdot\frac{\nu}{2\tau^2}\cdot2\tau^2g(2\tau^2s)=2\nu g(2\tau^2s)$, and \eqref{eq:S-Psi} becomes
\begin{equation}\label{eq:S-general}
\Ss_\tau(\Dm)=2\nu\,g(\zeta)\,\Dm,\qquad \zeta=2\tau^2\abs{\Dm}^2=\tau^2\gd^2=\Wi^2,
\end{equation}
with dissipation potential $\Phi_\tau=\frac{\nu}{2\tau^2}G(\zeta)$. In simple shear $\boldsymbol u=(\gd y,0,0)$ the only nonzero components of $\Dm$ are $D_{xy}=D_{yx}=\gd/2$, so $2\abs{\Dm}^2=\gd^2$ and the shear stress is
\begin{equation}\label{eq:simple-shear}
S_{xy}=\nu\,\gd\,g(\Wi^2).
\end{equation}
Thus $g$ is the viscosity function, the ratio of the apparent viscosity to its low-rate value. Frame indifference, the dissipation potential and dimensional analysis have reduced the constitutive law to a single function of a single variable, the square of the Weissenberg number.

\subsection{The Newtonian limit and the kinetic theory of gases}\label{sec:kinetic}
Hypothesis (C6) gives $g(0)=1$. If $g$ is smooth,
\begin{equation}\label{eq:g-expansion}
g(\zeta)=1+a_1\zeta+a_2\zeta^2+O(\zeta^3),\qquad\zeta=\Wi^2 ,
\end{equation}
and the Navier--Stokes equations are the truncation $g\equiv1$, for which $\diver(2\nu\Dm)=\nu\nabla^2\boldsymbol u$. The first coefficient is a material property. For a dilute gas it can be computed exactly in thermostatted simple shear, both for the BGK model \citep{BGK1954} and for the Boltzmann gas of Maxwell molecules (appendix~\ref{app:bgk}; \citealt{GarzoSantos2003}):
\begin{equation}\label{eq:gkin}
g_{\rm kin}(\Wi^2)=\frac1{(1+2\alpha)^2},\qquad 3\alpha(1+2\alpha)^2=\Wi^2,\qquad g_{\rm kin}=1-\tfrac43\Wi^2+\tfrac{28}{9}\Wi^4-\cdots .
\end{equation}
A gas is therefore weakly shear-thinning, $a_1=-\frac43$. Two facts about $g_{\rm kin}$, recalled in appendix~\ref{app:bgk} and visible in figure~\ref{fig:viscosity}, matter here. First, the series in \eqref{eq:gkin} converges only for $\Wi<\sqrt2/3\approx0.47$; that this Chapman--Enskog-type expansion has a finite radius of convergence for Maxwell molecules, and diverges for hard spheres, was shown by \citet{SantosBreyDufty1986}. Kinetic theory therefore provides a Weissenberg-number expansion of the stress, not a closed constitutive law valid at $\Wi\gtrsim1$. Second, the exact kinetic shear stress $\Wi\,g_{\rm kin}$ reaches a maximum at $\Wi=\sqrt6$ and decreases beyond it (figure~\ref{fig:viscosity}\,$b$). A decreasing flow curve makes the corresponding continuum model ill posed (it is the mechanism of shear banding), and $g_{\rm kin}$ tends to zero, so the stress grows more slowly than in a Newtonian fluid. The exact kinetic function cannot serve as the constitutive law of a continuum model at large $\Wi$; only its expansion for small $\Wi$ is meaningful, consistently with \S\,\ref{sec:where}, where we found that the continuum description fails at $\Wi\gtrsim1$.

\subsection{Admissibility}
The behaviour of $g$ for $\zeta\gtrsim1$ is therefore not fixed by physics, and we fix it by two requirements.
\begin{enumerate}
\item[(A1)] \emph{Monotone flow curve}: $g(\zeta)>0$ and $g(\zeta)+2\zeta g'(\zeta)>0$ for all $\zeta\ge0$.
\item[(A2)] \emph{Superlinear growth}: $g(\zeta)\ge\kappa(1+\zeta^m)$ for all $\zeta\ge0$, for some $m\ge1$ and $\kappa>0$.
\end{enumerate}
In simple shear, $\dd S_{xy}/\dd\gd=\nu(g+2\zeta g')$ by \eqref{eq:simple-shear}, so (A1) states that the flow curve is increasing; it excludes the shear-banding instabilities and non-uniqueness associated with non-monotone constitutive laws. For $\Dm\neq\boldsymbol 0$ the Hessian of $\Phi_\tau$ has the eigenvalue $2\nu g$ on the directions orthogonal to $\Dm$ and $2\nu(g+2\zeta g')$ in the direction of $\Dm$ (at $\Dm=\boldsymbol 0$ it is $2\nu$ times the identity), so (A1) is equivalent to its positive definiteness and implies the strict convexity of $\Phi_\tau$. Condition (A2) makes the stress grow at least like $\abs{\Dm}^{2m+1}$, so that the dissipation controls the velocity gradient in $L^r$ with $r=2m+2\ge4$; since $r>3$, this bounds the velocity (\S\,\ref{sec:bounded}). The Navier--Stokes truncation $g\equiv1$ violates (A2), and the exact kinetic function violates both (A1) and (A2).

\begin{lemma}\label{lem:quadratic}
A quadratic viscosity function $g(\zeta)=1+a_1\zeta+a_2\zeta^2\neq1$ satisfies (A1)--(A2) if and only if either $a_2=0<a_1$ (then $m=1$), or $a_2>0$ and $a_1\ge0$, or $a_2>0$ and $9a_1^2<20a_2$ (then $m=2$).
\end{lemma}

\begin{proof}
If $a_2<0$, $g\to-\infty$. If $a_2=0$, (A2) holds if and only if $a_1>0$, and then $g+2\zeta g'=1+3a_1\zeta>0$. If $a_2>0$, (A2) holds with $m=2$ if and only if $g>0$ on $[0,\infty)$, since $g/(1+\zeta^2)\to a_2>0$. The flow-curve slope is $q(\zeta)=g+2\zeta g'=1+3a_1\zeta+5a_2\zeta^2$. If $a_1\ge0$, both $q$ and $g$ are positive. If $a_1<0$, the vertex of $q$ lies at $\zeta>0$, so $q>0$ on $[0,\infty)$ if and only if $9a_1^2<20a_2$; then $a_1^2<4a_2$, so $g$ has no real root either. Conversely, if $9a_1^2\ge20a_2$ with $a_1<0$, $q$ vanishes somewhere on $(0,\infty)$.
\end{proof}

\subsection{The corrected equations}\label{sec:corrected}
Lemma~\ref{lem:quadratic} leaves two minimal choices.

\emph{The Navier--Stokes--Ladyzhenskaya (NSL) system.} If $a_1>0$, the linear function $g=1+a_1\zeta$ is admissible. Rescaling $\tau$ by $\sqrt{a_1}$ makes $a_1=1$; since relaxation times defined by different experiments differ by factors of order one, we normalise $a_1=1$ and set $\tau=\tau_M$:
\begin{equation}\label{eq:g1}
g_1(\zeta)=1+\zeta,\qquad\Ss_\tau(\Dm)=2\nu\bigl(1+\tau_M^2\gd^2\bigr)\Dm=2\nu\Dm+4\nu\tau_M^2\abs{\Dm}^2\Dm,
\end{equation}
with dissipation potential $\Phi_\tau=\nu\abs{\Dm}^2+\nu\tau_M^2\abs{\Dm}^4$.
This is the modified Navier--Stokes system proposed by \citet{Ladyzhenskaya1967,Ladyzhenskaya1969}, with stress $2(\nu_0+\nu_1\abs{\Dm}^2)\Dm$; what the present derivation adds is the identification $\nu_0=\nu$, $\nu_1=2\nu\tau_M^2$, which fixes Ladyzhenskaya's free coefficient by a measured material constant up to a factor of order one.

\emph{The kinetic-sign variant (NSL-K).} To keep the kinetic coefficient $a_1=-\frac43$, lemma~\ref{lem:quadratic} requires $a_2>\frac{9}{20}a_1^2=\frac45$. We take $a_2=1$,
\begin{equation}\label{eq:g2}
g_2(\zeta)=1-\tfrac43\zeta+\zeta^2 ,
\end{equation}
which reproduces $g_{\rm kin}$ to within $2\times10^{-4}$ at $\Wi=0.1$ and $1.2\times10^{-2}$ at $\Wi=0.3$, whereas $g_1$ differs from it by $2.3\times10^{-2}$ and $0.19$. The coefficient $a_2$ matters only for $\Wi\gtrsim1$, where no constitutive law is accurate, and any $a_2>\frac45$ gives a model with the same properties.

\begin{figure}
\centerline{\includegraphics[width=\textwidth]{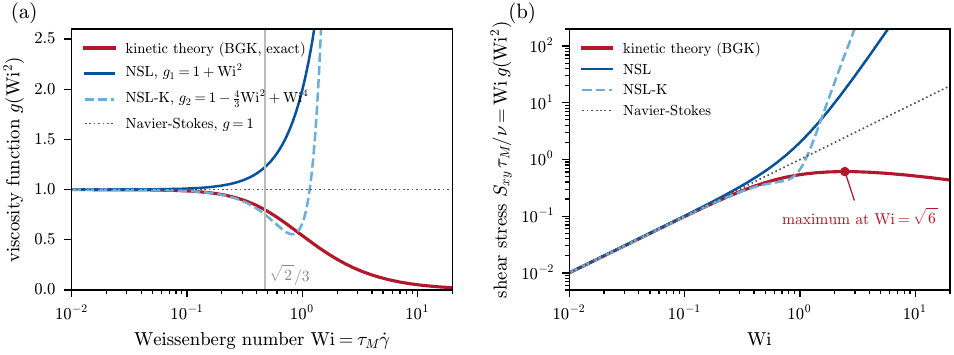}}
\caption{($a$) Viscosity functions: exact kinetic theory of a dilute gas (BGK model or Maxwell molecules, \eqref{eq:gkin}), the NSL function $g_1$, the kinetic-sign variant $g_2$ and the Navier--Stokes value $g=1$. The vertical line marks the radius of convergence $\Wi=\sqrt2/3$ of the kinetic Weissenberg-number expansion. ($b$) The corresponding flow curves $S_{xy}\tau_M/\nu=\Wi\,g(\Wi^2)$. The kinetic flow curve has a maximum at $\Wi=\sqrt6$ and violates the admissibility condition (A1) beyond it; $g_1$ and $g_2$ are admissible and coincide with the Navier--Stokes and kinetic curves for $\Wi\ll1$.}
\label{fig:viscosity}
\end{figure}

Collecting \eqref{eq:momentum} and \eqref{eq:S-general}, the corrected equations are
\begin{equation}\label{eq:NSL}
\frac{\partial\boldsymbol u}{\partial t}+(\boldsymbol u\boldsymbol\cdot\boldsymbol\nabla)\boldsymbol u+\boldsymbol\nabla p=\diver\bigl[2\nu\,g\bigl(\tau^2\gd^2\bigr)\Dm\bigr]+\boldsymbol f,\qquad\diver\boldsymbol u=0,
\end{equation}
with $g=g_1$ for the NSL system; for $g_1$ the right-hand side is $\nu\nabla^2\boldsymbol u+\diver(4\nu\tau^2\abs{\Dm}^2\Dm)+\boldsymbol f$. In units of a speed $U$ and a length $L$,
\begin{equation}\label{eq:NSL-dimensionless}
\frac{\partial\hat{\boldsymbol u}}{\partial\hat t}+(\hat{\boldsymbol u}\boldsymbol\cdot\hat{\boldsymbol\nabla})\hat{\boldsymbol u}+\hat{\boldsymbol\nabla}\hat p=\frac1{\Rey}\,\hat{\boldsymbol\nabla}\boldsymbol\cdot\bigl[2\,g\bigl(\Wi_0^2\hat{\gd}^{\,2}\bigr)\hat{\Dm}\bigr]+\hat{\boldsymbol f},\qquad\Rey=\frac{UL}{\nu},\qquad\Wi_0=\frac{\tau_MU}{L}.
\end{equation}
For air at $U=1$\,m\,s$^{-1}$ and $L=1$\,cm, $\Wi_0=1.8\times10^{-8}$: the corrected equations contain one new dimensionless number, tiny in practice. Smooth solutions satisfy the energy balance
\begin{equation}\label{eq:energy}
\frac{\dd}{\dd t}\int\frac{\abs{\boldsymbol u}^2}{2}\dd V=-\int2\nu\,g(\zeta)\abs{\Dm}^2\dd V+\int\boldsymbol f\boldsymbol\cdot\boldsymbol u\dd V ,
\end{equation}
with positive dissipation by (A1). The corrected system is second order in space, like \eqref{eq:NS}, and takes the same boundary conditions; Galilean invariance and frame indifference are preserved.

\subsection{Effects neglected by both models}\label{sec:neglected}
Hypothesis (C1) excludes memory. For a Maxwell-type fluid the stress relaxes over the time $\tau_M$, and an expansion for slow processes produces, after the Newtonian term, contributions of relative size $O(\Wi)$, among them normal-stress differences: in thermostatted BGK shear flow $(P_{xx}-P_{yy})/\abs{P_{xy}}=2\Wi+O(\Wi^3)$ (appendix~\ref{app:bgk}). Compressibility enters at relative order of the Mach number and viscous heating at relative order of the Brinkman number. The Navier--Stokes equations neglect all of these. The correction in \eqref{eq:NSL} is of relative size $O(\Wi^2)$, smaller than these neglected effects. It is therefore not a more accurate molecular law but a regularisation within the modelling error of \eqref{eq:NS}, chosen so that the model remains well posed exactly where \eqref{eq:NS} loses validity, and so that its single coefficient is a measured property of the fluid.
\section{Properties of the corrected equations}\label{sec:properties}

For both viscosity functions $g_1$ and $g_2$, \eqref{eq:NSL} describes a fluid with shear-dependent viscosity of power-law type, with growth exponent $r=2m+2$: $r=4$ for $g_1$ ($m=1$) and $r=6$ for $g_2$ ($m=2$). Lemma~\ref{lem:structure} in appendix~\ref{app:proofs} gives the structural inequalities, with explicit constants, on which everything below rests. We consider the whole space $\mathbb R^3$ or a periodic box, a force $\boldsymbol f\in L^2(0,T;L^2)$, write $\norm{\cdot}$ for the $L^2$ norm over the domain, and denote by
\begin{equation}\label{eq:ET}
E_T=\tfrac12\norm{\boldsymbol u_0}^2+K_T\int_0^T\norm{\boldsymbol f}\dd t,\qquad K_T=\norm{\boldsymbol u_0}+\int_0^T\norm{\boldsymbol f}\dd t,
\end{equation}
an upper bound for the energy supplied up to time $T$.

\subsection{Bounded velocity}\label{sec:bounded}
\begin{theorem}[\citealt{Ladyzhenskaya1967,Ladyzhenskaya1969}; \citealt{Malek1996}]\label{thm:main}
Let $g=g_1$ or $g=g_2$, with $r=4$ or $r=6$ respectively. Let $\boldsymbol u_0\in H^1$ be divergence-free with $\boldsymbol\nabla\boldsymbol u_0\in L^r$, and let $\boldsymbol f\in L^2(0,T;L^2)$. Then \eqref{eq:NSL} has a unique solution on $[0,T]$ with $\boldsymbol u\in C([0,T];H^1)\cap L^2(0,T;H^2)$, $\boldsymbol\nabla\boldsymbol u\in L^\infty(0,T;L^r)$ and $\partial_t\boldsymbol u\in L^2(0,T;L^2)$, and
\begin{equation}\label{eq:Linfty}
\sup_{0\le t\le T}\max_{\boldsymbol x}\abs{\boldsymbol u(\boldsymbol x,t)}<\infty .
\end{equation}
\end{theorem}

Global existence and uniqueness of solutions of Ladyzhenskaya's equations for growth exponents of at least $5/2$, which include $r=4$ and $r=6$, are due to \citet{Ladyzhenskaya1967,Ladyzhenskaya1969}; see also \citet{DuGunzburger1991} and, for the general theory of fluids with shear-dependent viscosity, \citet[chap.~5]{Malek1996} and \citet{Bulicek2010}. In the periodic and whole-space settings the energy, enstrophy and time-derivative estimates of that theory give the stated regularity, and the bound on the velocity follows from Morrey's inequality because $r>3$. A self-contained proof with explicit constants, for a structural class of viscosity functions that contains $g_1$ and $g_2$, is provided in the supplementary material. The mechanism is transparent from the estimates, which we recall for $g_1$.

\emph{Energy.} By \eqref{eq:energy} with $2\nu g_1(\zeta)\abs{\Dm}^2=2\nu\abs{\Dm}^2+4\nu\tau^2\abs{\Dm}^4$,
\begin{equation}\label{eq:energy-bound}
\tfrac12\norm{\boldsymbol u(t)}^2+2\nu\int_0^t\!\!\int\abs{\Dm}^2\dd V\dd s+4\nu\tau^2\int_0^t\!\!\int\abs{\Dm}^4\dd V\dd s\le E_T :
\end{equation}
the energy input controls the space--time integral of $\abs{\Dm}^4$, at a level $E_T/(4\nu\tau^2)$, whereas for \eqref{eq:NS} only $\abs{\Dm}^2$ is controlled.

\emph{Enstrophy.} Vortex stretching enters the enstrophy balance through a term bounded by $\norm{\boldsymbol\nabla\boldsymbol u}_{L^3}^3$, which for \eqref{eq:NS} cannot be controlled by the dissipation unless the data are small. Here H\"older's inequality gives $\norm{\boldsymbol\nabla\boldsymbol u}_{L^3}^3\le\norm{\boldsymbol\nabla\boldsymbol u}\,\norm{\boldsymbol\nabla\boldsymbol u}_{L^4}^2$, whose second factor is integrable in time by \eqref{eq:energy-bound}; the monotone corrected stress only adds dissipation, and Gr\"onwall's inequality bounds $\norm{\boldsymbol\nabla\boldsymbol u(t)}$ on every finite interval.

\emph{Time derivative and Morrey's inequality.} Testing the momentum equation with $\partial_t\boldsymbol u$ gives
\begin{equation}\label{eq:timeder}
\norm{\partial_t\boldsymbol u}^2+\frac{\dd}{\dd t}\int\Phi_\tau(\Dm)\dd V=-\bigl((\boldsymbol u\boldsymbol\cdot\boldsymbol\nabla)\boldsymbol u,\partial_t\boldsymbol u\bigr)+(\boldsymbol f,\partial_t\boldsymbol u),
\end{equation}
because the corrected stress is the gradient of $\Phi_\tau$. The right-hand side is integrable in time, so $\int\Phi_\tau(\Dm)\dd V\ge\nu\tau^2\int\abs{\Dm}^4\dd V$ stays bounded and $\boldsymbol\nabla\boldsymbol u$ is bounded in $L^4$ at every time. In three dimensions a function whose gradient lies in $L^r$ with $r>3$ is bounded, $\max_{\boldsymbol x}\abs{\boldsymbol u}\le C(\norm{\boldsymbol u}+\norm{\boldsymbol\nabla\boldsymbol u}_{L^r})$, which gives \eqref{eq:Linfty}.

The threshold $r>3$ explains the growth condition (A2): the Smagorinsky stress $\propto\abs{\Dm}\Dm$ corresponds to $r=3$, exactly the borderline case, whereas the leading analytic correction, quadratic in $\abs{\Dm}$, gives $r=4$. Theorem~\ref{thm:main} bounds the velocity, not the strain. Whether $\boldsymbol\nabla\boldsymbol u$ can become unbounded while $\boldsymbol u$ stays bounded is an open problem of the regularity theory of nonlinear systems in the symmetric gradient, unresolved even for the stationary $p$-Stokes system in three dimensions \citep{Diening2014}; in two dimensions the corresponding gradients are H\"older continuous \citep{Kaplicky1999}. A singularity of the type announced by \citet{OpenAI2026}, in which the velocity itself becomes unbounded, is excluded.

\subsection{Consistency with the Navier--Stokes equations}\label{sec:consistency}
The corrected equations are useful only if they reproduce \eqref{eq:NS} wherever the latter are valid. The following estimate quantifies this in terms of the Weissenberg number of the Navier--Stokes flow. It is a standard energy estimate; we state it because its explicit form is what the discussion below uses.

\begin{proposition}\label{thm:consistency}
Let $g=g_1$ or $g=g_2$, and let $\boldsymbol u$ be a solution of \eqref{eq:NS} on $[0,T]$ with $\boldsymbol u\in C([0,T];H^1)\cap L^2(0,T;H^2)$, $\partial_t\boldsymbol u\in L^2(0,T;L^2)$ and $M=\sup_{\boldsymbol x,t}\abs{\Dm}<\infty$, whose data satisfy the assumptions of theorem~\ref{thm:main}. Let $\boldsymbol u_\tau$ be the solution of \eqref{eq:NSL} with the same data. Then
\begin{equation}\label{eq:consistency}
\max_{0\le t\le T}\norm{\boldsymbol u_\tau(t)-\boldsymbol u(t)}\le C_g\,(1+2\tau^2M^2)^{m-1}(\tau M)^2\sqrt{E_T}\;e^{MT},
\end{equation}
with $C_{g_1}=2$ ($m=1$) and $C_{g_2}=\frac83(1+\sqrt2)\approx6.4$ ($m=2$).
\end{proposition}

\noindent\emph{Derivation for $g_1$.} Let $\boldsymbol w=\boldsymbol u_\tau-\boldsymbol u$. Subtracting the two momentum equations and taking the scalar product with $\boldsymbol w$, the convective terms reduce to $\int\boldsymbol w\boldsymbol\cdot\Dm(\boldsymbol u)\boldsymbol w\dd V\le M\norm{\boldsymbol w}^2$, and the stresses give $(\Ss_\tau(\Dm_\tau)-2\nu\Dm,\Dm_\tau-\Dm)=(\Ss_\tau(\Dm_\tau)-\Ss_\tau(\Dm),\Dm_\tau-\Dm)+(\mathsfbi G,\Dm_\tau-\Dm)$, where $\Dm_\tau$, $\Dm$ are the rates of strain of $\boldsymbol u_\tau$, $\boldsymbol u$ and $\mathsfbi G=\Ss_\tau(\Dm)-2\nu\Dm=4\nu\tau^2\abs{\Dm}^2\Dm$ is the correction evaluated on the Navier--Stokes flow. By the monotonicity of the stress (lemma~\ref{lem:structure}) the first term is at least $2\nu\norm{\Dm_\tau-\Dm}^2$; the second is at most $\nu\norm{\Dm_\tau-\Dm}^2+\norm{\mathsfbi G}^2/(4\nu)$. Since $\abs{\mathsfbi G}\le4\nu\tau^2M^2\abs{\Dm}$,
\[
\frac{\dd}{\dd t}\norm{\boldsymbol w}^2\le2M\norm{\boldsymbol w}^2+8\nu\tau^4M^4\norm{\Dm}^2 .
\]
With $\boldsymbol w(0)=0$ and the Navier--Stokes energy inequality $2\nu\int_0^T\norm{\Dm}^2\dd t\le E_T$, Gr\"onwall's inequality gives $\norm{\boldsymbol w}^2\le4\tau^4M^4E_Te^{2MT}$. The proof for both models is in appendix~\ref{app:consistency}.\hfill$\square$

Since $\gd=\sqrt2\abs{\Dm}$, $2(\tau M)^2=\Wi_{\max}^2$, the square of the maximal Weissenberg number of the flow, and for $g_1$ \eqref{eq:consistency} reads $\max_t\norm{\boldsymbol u_\tau-\boldsymbol u}\le\Wi_{\max}^2\sqrt{E_T}\,e^{MT}$: relative to the velocity scale $\sqrt{E_T}$, the two solutions differ by at most $\Wi_{\max}^2e^{MT}$, and $\Wi_{\max}^2$ is at most of order $10^{-6}$ for the flows in figure~\ref{fig:reynolds}($b$). The factor $e^{MT}$ is the generic worst-case amplification of perturbations of \eqref{eq:NS}; in turbulent flows it limits the estimate to the usual predictability horizon, and \S\,\ref{sec:tgv} shows that in practice the difference is far smaller. The same proof holds with $e^{2M(t-s)}$ replaced by $\exp\bigl(2\int_s^t\max_{\boldsymbol x}\abs{\Dm}\dd\sigma\bigr)$, which is useful when the strain of the Navier--Stokes flow varies strongly in time.

\subsection{The limit of vanishing relaxation time}\label{sec:limit}
As $\tau\to0$ the extra stress vanishes in the mean even for flows that are not smooth. For $g_1$, by the Cauchy--Schwarz inequality and \eqref{eq:energy-bound},
\begin{equation}\label{eq:extra-L1}
\begin{aligned}
\int_0^T\!\!\int4\nu\tau^2\abs{\Dm}^3\dd V\dd t&\le4\nu\tau^2\Bigl(\int_0^T\!\!\int\abs{\Dm}^2\dd V\dd t\Bigr)^{1/2}\Bigl(\int_0^T\!\!\int\abs{\Dm}^4\dd V\dd t\Bigr)^{1/2}\\
&\le4\nu\tau^2\Bigl(\frac{E_T}{2\nu}\Bigr)^{1/2}\Bigl(\frac{E_T}{4\nu\tau^2}\Bigr)^{1/2}=\sqrt2\,E_T\,\tau ,
\end{aligned}
\end{equation}
and an analogous bound, also of order $\tau$, holds for $g_2$ (appendix~\ref{app:limit}).

\begin{proposition}\label{prop:limit}
Let $g=g_1$ or $g=g_2$, let $\boldsymbol u_0\in L^2$ be divergence-free and $\boldsymbol f\in L^2(0,T;L^2)$, and let $\boldsymbol u_\tau$ be the solution of theorem~\ref{thm:main} with the heat-mollified initial datum $e^{\tau\nabla^2}\boldsymbol u_0$. Then along a sequence $\tau_k\to0$ the solutions $\boldsymbol u_{\tau_k}$ converge to a Leray--Hopf weak solution of \eqref{eq:NS}, that is, to a weak solution satisfying the energy inequality $\frac12\norm{\boldsymbol u(t)}^2+2\nu\int_0^t\norm{\Dm}^2\dd s\le\frac12\norm{\boldsymbol u_0}^2+\int_0^t(\boldsymbol f,\boldsymbol u)\dd s$.
\end{proposition}

Proof of the proposition \ref{prop:limit} is given in appendix~\ref{app:limit}. The compactness part of the argument is the classical one by which Leray--Hopf solutions are constructed \citep{Lions1969,Robinson2016}: the energy equality gives bounds independent of $\tau$, and \eqref{eq:extra-L1} and its analogue show that the extra stress tends to zero in $L^1$, so that the limit is a weak solution of \eqref{eq:NS}. The energy inequality with the Newtonian constant $2\nu$ is immediate for $g_1$, because $g_1\ge1$, but not for $g_2$, whose minimum is $\frac59$. Appendix~\ref{app:limit} shows that it nevertheless holds: in the limit only the region of small $\zeta$, where $g_2\approx1$, contributes to the dissipation. If \eqref{eq:NS} has a smooth solution, weak--strong uniqueness \citep{Robinson2016} implies that the whole family converges to it.

\subsection{The announced blow-up}\label{sec:announced}
The forces admitted in the Millennium Problem \citep{Fefferman2006} are smooth and decay rapidly in space and time; in particular they are square integrable in space and time. Theorem~\ref{thm:main} therefore applies to every such force, including that of \citet{OpenAI2026}: \emph{the corrected system has a global solution with bounded velocity on every finite time interval, so the announced velocity blow-up cannot occur in it.} The new question is where, and when, the announced flow leaves the Newtonian regime.

In the reconstruction of \citet{LeiRen2026}, the leading-order flow is axisymmetric, with similarity variables $R=r^2/(2\lambda^2)$, $Z=z/\lambda^{1-\delta}$ and $\lambda=[(1-t)/(1-Z^2)]^{1/2}$, a small parameter $0<\delta<1/200$, and velocity
\begin{equation}\label{eq:profile}
u^\theta=\lambda^{-1-\delta}U^\theta(R,Z),\qquad u^z=\lambda^{-1-\delta}U^z(R,Z),\qquad u^r=\lambda^{-1}U^r(R,Z),
\end{equation}
with smooth profiles (singular time $t=1$, $\nu=1$); here $d=1-Z^2$ and $L=1-\delta Z^2$. Differentiating with the chain rule ($\partial_r=\sqrt{2R}\,\lambda^{-1}\partial_R$ on functions of $R$) gives the shear components $D_{r\theta}=\frac12\lambda^{-2-\delta}\mathcal S^\theta$ and $D_{rz}=\frac12\lambda^{-2-\delta}\mathcal S^z+O(\lambda^{-2+\delta})$, with $\mathcal S^\theta=\sqrt{2R}\,\partial_RU^\theta-U^\theta/\sqrt{2R}$ and $\mathcal S^z=\sqrt{2R}\,\partial_RU^z$; all other components are $O(\lambda^{-2})$ (proposition~\ref{prop:profile} in appendix~\ref{app:profile}). Hence
\begin{equation}\label{eq:zeta-profile}
\begin{gathered}
\zeta=\Wi^2=\tau^2\lambda^{-4-2\delta}\bigl[(\mathcal S^\theta)^2+(\mathcal S^z)^2+O(\lambda^{2\delta})\bigr],\\
\zeta\ge\tau^2(1-t)^{-2-\delta}(\mathcal S^\theta)^2\quad\text{on }z=0 .
\end{gathered}
\end{equation}
On the stress annulus of the construction $\mathcal S^\theta\neq0$ \citep{LeiRen2026}. The corrected and Navier--Stokes stresses of the announced flow therefore coincide, to relative accuracy $\zeta$, until a time of order $\tau^{2/(2+\delta)}\approx\tau$ before the singular time; after that the corrected stress dominates, and in every case theorem~\ref{thm:main} keeps the velocity of the corrected solution bounded. That the corrected solution itself follows the singular one until then is plausible but not proved. With the time-dependent form of proposition~\ref{thm:consistency}, and $\max_{\boldsymbol x}\abs{\Dm}$ of order $(1-t)^{-1-\delta/2}$ for the profile, the amplification factor and the defect term grow like powers of $1/(1-t)$, so the estimate keeps the two solutions close only until a time before the singular time that is a positive power of $\tau$. In the dyadic model of \S\,\ref{sec:dyadic}, where the comparison can be computed, the corrected solution does follow the singular one until less than one relaxation time before the singularity.
\section{Numerical demonstrations}\label{sec:numerics}

We test the two properties that matter physically: the correction removes singularities that the uncorrected equations develop, and it leaves regular flows unchanged at relative order $\tau^2$. Direct simulation of the forced blow-up of \citet{OpenAI2026} is beyond reach, because its profile spans many decades of scale. We therefore use two model problems in which finite-time blow-up of the uncorrected dynamics is a theorem, a dyadic model of the Navier--Stokes cascade (\S\,\ref{sec:dyadic}) and the supercritical fractal Burgers equation (\S\,\ref{sec:burgers}), and a regular three-dimensional flow, the Taylor--Green vortex (\S\,\ref{sec:tgv}). In the model problems a quantity $S$ with the dimension of an inverse time plays the role of the strain rate and $\tau S$ that of the Weissenberg number. A truncated or discretised system cannot blow up; the signature of blow-up is that peak values grow without bound as the resolution is increased, while a regular solution shows convergence. The numerical methods are summarised in appendix~\ref{app:methods}.

\subsection{A dyadic model of the cascade}\label{sec:dyadic}
The dyadic model of \citet{KatzPavlovic2005} and \citet{Cheskidov2008} represents the velocity by amplitudes $u_n(t)$ on shells of wavenumber $\lambda^n$, coupled by an energy-conserving nearest-neighbour transfer. With the dissipation multiplied by the viscosity function, and truncated to $N$ shells,
\begin{equation}\label{eq:dyadic}
\frac{\dd u_n}{\dd t}=-\nu\,g\bigl(\tau^2S^2\bigr)\lambda^{2\beta n}u_n+\lambda^nu_{n-1}^2-\lambda^{n+1}u_nu_{n+1},\qquad S^2=\sum_{n=0}^{N-1}\lambda^{2n}u_n^2,
\end{equation}
for $n=0,\dots,N-1$, with $u_{-1}=u_N=0$. Here $\lambda^n\abs{u_n}$ is the inverse turnover time of shell $n$ and $S$ is the analogue of the strain rate; because the model has no spatial structure, the viscosity function is evaluated at the global strain. For $g\equiv1$, $N=\infty$ and dissipation degree $\beta<\frac13$, \citet{Cheskidov2008} proved that solutions with nonnegative data of sufficient size blow up in finite time; for the truncated system the corrected dissipation gives the bound
\begin{equation}\label{eq:dyadic-bound}
\frac12\frac{\dd S^2}{\dd t}\le-\nu\bigl(1+\tau^2S^2\bigr)S^2+(\lambda^2-1)S^3\qquad\Longrightarrow\qquad S(t)\le\max\Bigl\{S(0),\frac{\lambda^2-1}{\nu\tau^2}\Bigr\},
\end{equation}
uniformly in $N$ (proposition~\ref{prop:dyadic}: the transfer terms telescope in the energy and contribute at most $(\lambda^2-1)S^3$ to the strain balance). Without the correction the same computation permits blow-up. We take $\lambda=2$, $\beta=\frac14$, $\nu=1$, $u_0(0)=40$ and $u_n(0)=0$ otherwise, and compare $g\equiv1$ with $g_1$ for $\tau=10^{-3}$ to $10^{-6}$.

\begin{figure}
\centerline{\includegraphics[width=\textwidth]{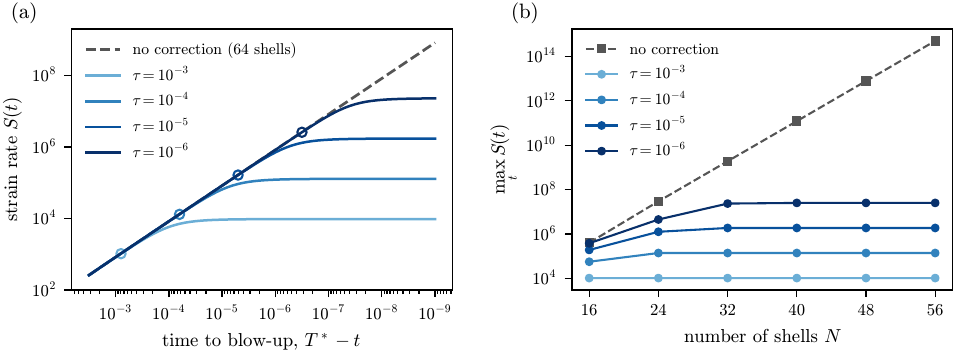}}
\caption{Dyadic model \eqref{eq:dyadic}. ($a$) Strain $S$ against the time $T^*-t$ remaining before the blow-up time of the uncorrected model ($64$ shells, dashed) and for the NSL correction ($56$ shells); circles mark the first departure by $1\%$. ($b$) Peak strain against the number of shells: without the correction it grows without bound, with the correction it converges.}
\label{fig:dyadic}
\end{figure}

Figure~\ref{fig:dyadic} shows the results. Without the correction the strain follows $S=0.836\,(T^*-t)^{-1.000}$ over six decades of $T^*-t$, with $T^*=0.0214535$, and the peak strain over the run grows by a factor $\lambda^6=64$ for every eight shells added (figure~\ref{fig:dyadic}\,$b$): the untruncated dynamics blows up at $T^*$. With the correction the solution follows the singular one until $T^*-t=0.79\tau$, $0.63\tau$, $0.50\tau$ and $0.32\tau$ for $\tau=10^{-3}$, $10^{-4}$, $10^{-5}$, $10^{-6}$ (first departure by $1\%$, when the uncorrected $\tau S$ reaches $1.05$ to $2.6$). The strain then saturates, reaches its maximum within $0.05\tau$ after $T^*$ and decays. The peak is independent of the number of shells, to the five digits computed, once $N\ge24$--$40$ (table~\ref{tab:dyadic}): the computation has converged, and the corrected flow passes through the singular time with $\tau S\le26$. The rigorous bound \eqref{eq:dyadic-bound}, $S\le3/\tau^2$, is far from sharp; the computed peaks scale as $\tau^{-1.13}$.

\begin{table}
\centering\small
\begin{tabular}{rccccc}
\toprule
$N$ & no correction & $\tau=10^{-3}$ & $\tau=10^{-4}$ & $\tau=10^{-5}$ & $\tau=10^{-6}$\\
\midrule
16 & $4.05\times10^{5}$ & $1.0400\times10^{4}$ & $5.662\times10^{4}$ & $1.921\times10^{5}$ & $3.839\times10^{5}$\\
24 & $2.96\times10^{7}$ & $1.0433\times10^{4}$ & $1.3992\times10^{5}$ & $1.2631\times10^{6}$ & $4.512\times10^{6}$\\
32 & $1.89\times10^{9}$ & $1.0433\times10^{4}$ & $1.3992\times10^{5}$ & $1.8769\times10^{6}$ & $2.3531\times10^{7}$\\
40 & $1.21\times10^{11}$ & $1.0433\times10^{4}$ & $1.3992\times10^{5}$ & $1.8769\times10^{6}$ & $2.5184\times10^{7}$\\
56 & $4.95\times10^{14}$ & $1.0433\times10^{4}$ & $1.3992\times10^{5}$ & $1.8769\times10^{6}$ & $2.5184\times10^{7}$\\
\midrule
$\tau\max S$ & --- & $10.43$ & $13.99$ & $18.77$ & $25.18$\\
\bottomrule
\end{tabular}
\caption{Dyadic model: peak strain $\max_{0\le t\le0.03}S(t)$ against the number of shells $N$, without correction and with the NSL viscosity function. The values for $N=48$ coincide with those for $N=40$ and $56$.}
\label{tab:dyadic}
\end{table}

\begin{figure}
\centerline{\includegraphics[width=\textwidth]{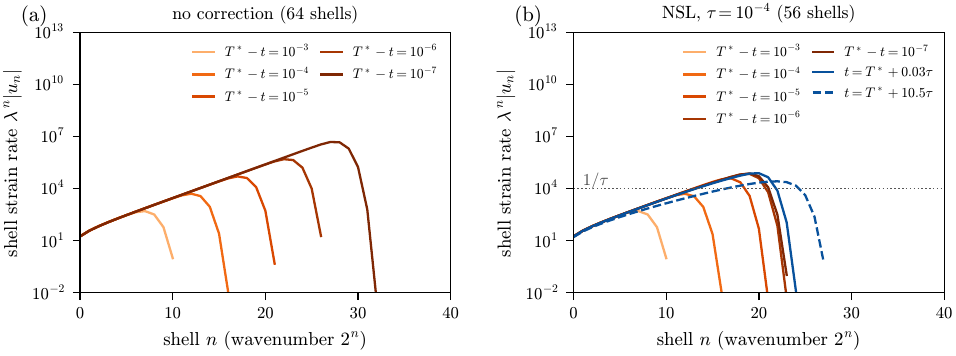}}
\caption{Dyadic model: shell strain rates $\lambda^n\abs{u_n}$ approaching the blow-up time $T^*$ of the uncorrected model. ($a$) Without correction the cascade front moves to ever higher shells. ($b$) With the NSL correction ($\tau=10^{-4}$) the front is arrested where the shell Weissenberg number $\tau\lambda^n\abs{u_n}$ is of order ten (dotted line: $\lambda^n\abs{u_n}=1/\tau$); the blue curves show the spectrum after $T^*$.}
\label{fig:cascade}
\end{figure}

Figure~\ref{fig:cascade} shows how the correction acts on the cascade. Without the correction, the shell strain rates $\lambda^n\abs{u_n}$ form a front that advances by five shells, and grows by a factor of ten, for every decade by which $T^*-t$ decreases, reaching ever smaller scales. With the correction the front stops: for $\tau=10^{-4}$ it remains near shell $22$ (shell $23$ at the singular time), the peak shell strain saturates at $7.4$--$7.7\times10^4\approx7.5/\tau$, and after the singular time the spectrum relaxes, its peak decreasing while it spreads slowly to higher shells. The correction does not truncate the cascade at a prescribed scale; the cut-off forms where the local Weissenberg number of the cascade reaches a value of order ten, as the effective-Reynolds-number bound \eqref{eq:reff} suggests. With the kinetic-sign variant $g_2$ the behaviour is the same, with peaks $\tau\max S=3.30$, $3.75$ and $4.27$ for $\tau=10^{-3}$, $10^{-4}$, $10^{-5}$, again independent of $N$.

\subsection{The supercritical fractal Burgers equation}\label{sec:burgers}
The one-dimensional equation
\begin{equation}\label{eq:burgers}
\frac{\partial u}{\partial t}+u\frac{\partial u}{\partial x}=-\nu\Lambda^{s}u+\nu\tau^2\frac{\partial}{\partial x}\Bigl[\Bigl(\frac{\partial u}{\partial x}\Bigr)^3\Bigr],\qquad \widehat{\Lambda^su}(k)=\abs{k}^s\hat u(k),
\end{equation}
on a periodic interval of length $2\pi$ is, for $\tau=0$ and $0<s<1$, the supercritical fractal Burgers equation, whose solutions can develop shocks, that is, an unbounded slope $\partial u/\partial x$, in finite time \citep{Alibaud2007,Kiselev2008,Dong2009}. The last term is the one-dimensional counterpart of the strain-activated part $4\nu\tau^2\abs{\Dm}^2\Dm$ of the NSL stress; the fractional dissipation is kept weak so that the uncorrected equation is singular. The correction bounds the slope: for Fourier--Galerkin approximations with any number of modes,
\begin{equation}\label{eq:burgers-bound}
\Bigl\|\frac{\partial u}{\partial x}(t)\Bigr\|\le\Bigl\|\frac{\partial u_0}{\partial x}\Bigr\|+\Bigl(\frac{t}{8\nu\tau^2}\Bigr)^{1/2}\norm{u_0},
\end{equation}
because the energy balance controls $\int\!\!\int(\partial_xu)^4$ and the slope balance contains the cubic term $\int(\partial_xu)^3\le\norm{\partial_xu}_{L^4}^2\norm{\partial_xu}$, exactly as in the enstrophy estimate of \S\,\ref{sec:bounded} (proposition~\ref{prop:burgers}). We take $s=\frac12$, $\nu=0.02$ and $u_0=\sin x$, for which the inviscid Burgers equation forms a shock at $t=1$.

\begin{figure}
\centerline{\includegraphics[width=\textwidth]{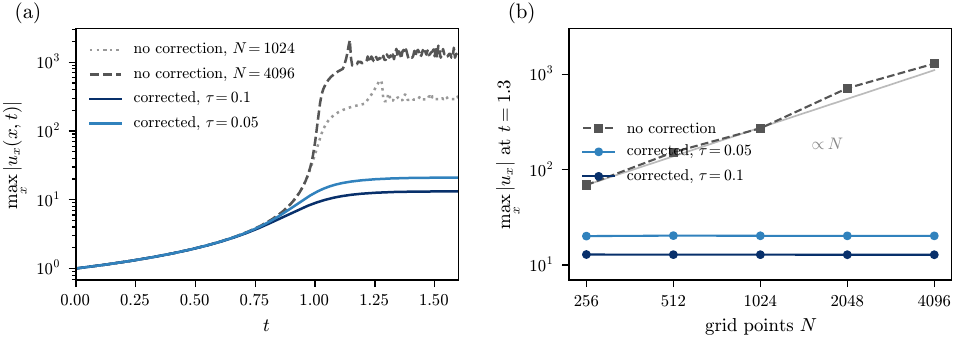}}
\caption{Fractal Burgers equation \eqref{eq:burgers}. ($a$) Maximal slope against time. ($b$) Maximal slope at $t=1.3$ against the number of grid points; the thin line is proportional to $N$.}
\label{fig:burgers}
\end{figure}

Without the correction the maximal slope grows in proportion to the resolution, from $69$ at $N=256$ to $1296$ at $N=4096$ grid points (figure~\ref{fig:burgers}): the computed solution carries a shock whose width is set by the grid. With the correction the maximal slope converges, with successive differences decreasing by factors of two to four, to $13.20$ for $\tau=0.1$ and $20.94$ for $\tau=0.05$, Weissenberg numbers $\tau\max\abs{\partial_xu}=1.32$ and $1.05$; recomputing with an alias-free discretisation changes these values by less than $0.05\%$. As in the dyadic model, the corrected and uncorrected solutions coincide, to $1\%$, until the slope reaches $\tau\max\abs{\partial_xu}=0.27$ ($\tau=0.1$) or $0.19$ ($\tau=0.05$) (figure~\ref{fig:burgers}\,$a$); thereafter the corrected slope saturates instead of diverging, reaching its maximum at $t\approx1.53$. The bound \eqref{eq:burgers-bound} holds with a wide margin: at $t=1.3$, $\norm{\partial_xu}=4.59$ against $52.3$ for $\tau=0.1$.

\subsection{The Taylor--Green vortex: regular flows are unchanged}\label{sec:tgv}
To measure the effect of the correction on a regular three-dimensional flow that stretches vorticity and produces a range of scales, we compute the Taylor--Green vortex \citep{TaylorGreen1937,Brachet1983} in a periodic box of side $2\pi$, with initial velocity $(\sin x\cos y\cos z,\,-\cos x\sin y\cos z,\,0)$, $\nu=1/400$ (so $\Rey=400$) and no force, in units in which the initial velocity amplitude and the box length scale are one. The NSL equations with $\tau=0.04$, $0.02$, $0.01$, $0.005$, $10^{-3}$, $10^{-4}$ and the Navier--Stokes equations are advanced together, with the same pseudo-spectral discretisation and time step, up to $t=10$, at resolutions $32^3$, $48^3$ and $64^3$; the case $\tau=10^{-3}$ was recomputed at $96^3$ and $128^3$. We measure the relative difference $d_\tau(t)=\norm{\boldsymbol u_\tau(t)-\boldsymbol u(t)}/\norm{\boldsymbol u(t)}$.

\begin{figure}
\centerline{\includegraphics[width=\textwidth]{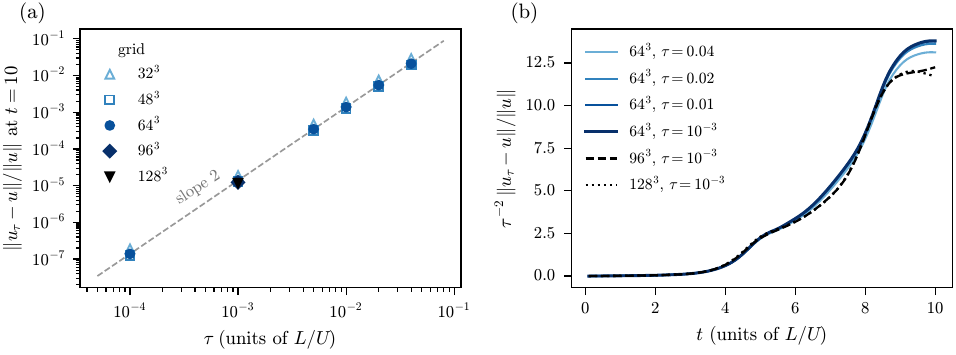}}
\caption{Taylor--Green vortex, $\Rey=400$. ($a$) Relative difference between the NSL and Navier--Stokes solutions at $t=10$ against $\tau$ at five resolutions (at $96^3$ and $128^3$ only for $\tau=10^{-3}$); the dashed line has slope $2$. ($b$) The difference divided by $\tau^2$ against time ($64^3$ for all $\tau$; $96^3$ and $128^3$ for $\tau=10^{-3}$).}
\label{fig:tgv}
\end{figure}

\begin{table}
\centering
\begin{tabular}{rccccc}
\toprule
$N$ & $\epsilon_{\max}$ & $E(10)$ & $\max\gd$ & $C(10)=d_\tau(10)/\tau^2$ & $C_{0.01}/C$\\
\midrule
32 & $0.01296$ & $0.05411$ & $15.09$ & $19.00$ & $0.9974$\\
48 & $0.01112$ & $0.05217$ & $9.47$ & $12.76$ & $0.9970$\\
64 & $0.01108$ & $0.05190$ & $11.40$ & $13.79$ & $0.9968$\\
96 & $0.01100$ & $0.05197$ & $10.16$ & $12.24$ & ---\\
128 & $0.01098$ & $0.05199$ & $10.26$ & $11.72$ & ---\\
\bottomrule
\end{tabular}
\caption{Taylor--Green vortex at $\Rey=400$: resolution study. $\epsilon_{\max}$, peak dissipation rate of the Navier--Stokes solution; $E(10)$, its kinetic energy at $t=10$; $\max\gd$, its maximal strain rate; $C(10)$ for $\tau=10^{-3}$; $C_{0.01}/C$, the same constant for $\tau=0.01$ divided by $C(10)$ (computed at $N\le64$ only).}
\label{tab:tgv}
\end{table}

\begin{figure}
\centerline{\includegraphics[width=\textwidth]{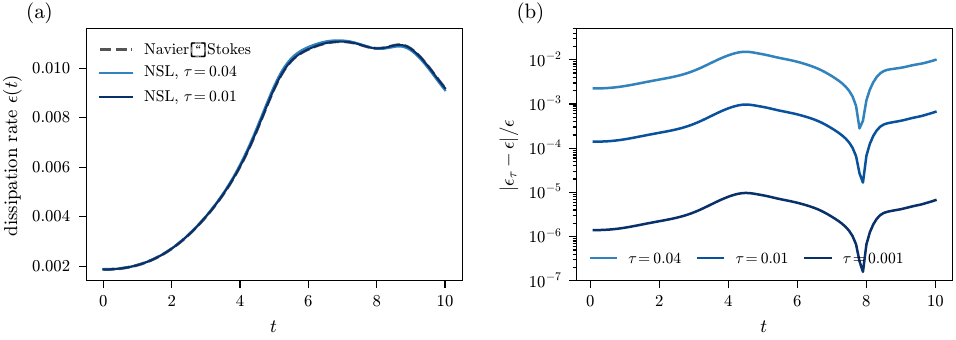}}
\caption{Taylor--Green vortex, $\Rey=400$, $64^3$. ($a$) Dissipation rate of the Navier--Stokes and NSL solutions, indistinguishable at this scale. ($b$) Relative change of the dissipation rate.}
\label{fig:tgv-diss}
\end{figure}

The difference obeys the $\tau^2$ law of proposition~\ref{thm:consistency} with a modest constant (figure~\ref{fig:tgv}). At every resolution at which all values of $\tau$ were computed, $d_\tau/\tau^2$ is independent of $\tau$ to $0.1\%$ for $\tau\le0.005$ and to $0.4\%$ for $\tau=0.01$, at all times; for $\tau=0.04$, where the maximal Weissenberg number reaches $0.44$, it is up to $5\%$ smaller. The constant grows from $0.016$ at $t=1$ to between $11$ and $14$ at $t=10$, depending on the resolution, as the flow develops small scales. At $t=10$ it decreases from $13.8$ at $64^3$ to $12.2$ at $96^3$ and $11.7$ at $128^3$, the successive differences shrinking by a factor of $2.9$, which suggests a resolution-independent value between $11$ and $11.5$ (table~\ref{tab:tgv}). In terms of the maximal Weissenberg number of the flow, $d_\tau(10)\approx0.1\,\Wi_{\max}^2$, with no sign of the exponential factor in \eqref{eq:consistency}. The dissipation rate changes by at most $1.5\%$ for $\tau=0.04$, $9.7\times10^{-4}$ for $\tau=0.01$ and $9.7\times10^{-6}$ for $\tau=10^{-3}$ (figure~\ref{fig:tgv-diss}). For air in a box with $L=1$\,cm, $\Rey=400$ corresponds to $U=0.6$\,m\,s$^{-1}$, so that $\tau=\Wi_0=1.1\times10^{-8}$ and the relative difference at $t=10\,L/U$ is about $10^{-15}$.

\section{Discussion}\label{sec:discussion}

\subsection{On the correction}
 The study performed in the paper shows first that singularities of the Navier--Stokes equations, if they occur, lie in the regime $\Wi\gtrsim1$ (\S\,\ref{sec:where}; for unforced singularities by classical criteria, for the announced one through its profile): they are properties of the Newtonian constitutive law beyond its domain of validity. Secondly, the simplest change of the constitutive law that is consistent with continuum thermodynamics and has the relaxation time as its only new parameter is Ladyzhenskaya's, whose solutions have bounded velocity by classical theory (theorem~\ref{thm:main}). It changes every regular flow by an amount proportional to $\Wi_{\max}^2$ (proposition~\ref{thm:consistency}), with a factor that can grow exponentially in time but is about $0.1$ in the Taylor--Green computation (\S\,\ref{sec:tgv}). For the description of real flows the corrected and uncorrected equations are indistinguishable; as models, the corrected one has bounded velocities for all smooth forcing of finite energy. Nothing here bears on the Navier--Stokes equations as a mathematical object.
It should be noted that the corrected equations are not a more accurate description of fluids at $\Wi\gtrsim1$. In that regime a gas is described by kinetic theory and a liquid by molecular dynamics, compressibility and memory are of leading order, and the exact kinetic stress of a sheared gas does not even define a well-posed continuum model (figure~\ref{fig:viscosity}\,$b$). 

\subsection{The sign and the coefficient of the correction}
The NSL function $g_1$ makes the viscosity grow with the shear rate, whereas kinetic theory gives a weakly shear-thinning gas, $a_1=-\frac43$. The kinetic-sign variant $g_2$ retains $a_1=-\frac43$ and the admissibility conditions, and all results above hold for it; in the dyadic model it arrests the cascade at a lower Weissenberg number (\S\,\ref{sec:dyadic}). The calibration by $\tau_M$ fixes the scale of the correction, not its exact coefficient: relaxation times measured in different ways differ by factors of order one, and the quartic coefficient of $g_2$ is constrained only by lemma~\ref{lem:quadratic}. The properties derived here depend only on the structure of $g$: $g(0)=1$, a flow curve whose slope is bounded below by a positive multiple of $1+\zeta^m$, and a stress that grows at least like $\abs{\Dm}^3$ (lemma~\ref{lem:structure}). A viscosity function fitted to data for a particular fluid at moderate $\Wi$ and extended admissibly would serve equally well.

\subsection{Comparison with other regularisations}
Hyperviscosity, $\nu\nabla^2$ replaced by $-\nu(-\nabla^2)^s$ with $s\ge\frac54$ \citep{Lions1969}, also gives global regularity, but it raises the order of the equations, requires additional boundary conditions at walls, acts linearly at every amplitude and has no measured coefficient. The $\alpha$-models \citep{Foias2002} and the Navier--Stokes--Voigt system \citep{Cao2006} modify the transport term or the time derivative with a length or time chosen as a regularisation parameter, and multipolar fluids \citep{NecasSilhavy1991} add higher velocity derivatives to the stress. The Smagorinsky model \citep{Smagorinsky1963} is closest in form: its stress $2(\nu+(C_s\Delta)^2\abs{\Dm})\Dm$ is of Ladyzhenskaya type, but its length is tied to the grid, its stress is not a smooth function of $\Dm$ at $\Dm=\boldsymbol 0$, and its growth exponent $r=3$ is exactly the borderline at which the bound on the velocity in \S\,\ref{sec:bounded} fails. The NSL correction keeps the order of the equations and the boundary conditions, is the leading term of an analytic expansion in $\Wi^2$ allowed by frame indifference, acts only at $\Wi\gtrsim1$, and has a single coefficient whose scale is a measured property of the fluid.

\subsection{Open questions}
The main open mathematical question is whether the strain of an NSL solution can become unbounded while its velocity stays bounded; it belongs to the regularity theory of parabolic systems of $p$-Laplacian type in the symmetric gradient, which in three dimensions is incomplete even for the stationary problem \citep{Diening2014}. No sign of such behaviour appears in the computations. The most direct physical test of the picture developed here would be a three-dimensional near-singular flow, such as antiparallel vortex reconnection or the Kida--Pelz flow, computed with and without the correction at a scale separation large enough for the arrest to occur within the resolved range; the dyadic model suggests that the arrest happens where the local Weissenberg number reaches values of order ten. Near walls, $\Wi^2\approx10^{-6}$ even in fast boundary layers (figure~\ref{fig:reynolds}\,$b$), so the correction is immaterial there, but the bound on the velocity for no-slip boundaries requires the boundary regularity theory of shear-thickening flows \citep{BeiraoDaVeiga2009,Bulicek2010}. Since a Navier--Stokes singularity reaches the speed of sound (\S\,\ref{sec:where}), the consistent setting for its final stage is compressible, and possibly fluctuating; the same constitutive correction can be inserted, acting on the deviatoric stress, in the compressible Navier--Stokes equations.

\section{Conclusions}\label{sec:conclusions}

A finite-time singularity of the incompressible Navier--Stokes equations, unforced or of the announced type, must drive the local Weissenberg number $\tau_M\gd$ beyond every bound; in the final relaxation time before an unforced singularity the flow reaches the speed of sound and the molecular scale, where the Newtonian constitutive law fails. The constitutive corrections whose only new parameter is $\tau_M$ reduce to a single viscosity function of $\Wi^2$. Kinetic theory fixes its first coefficient but, because its expansion converges only for $\Wi<0.47$ and the exact kinetic flow curve is non-monotone. Among the admissible quadratic corrections the simplest is Ladyzhenskaya's modified Navier--Stokes system with $\nu_1=2\nu\tau_M^2$, whose classical theory keeps the velocity bounded for every smooth force of finite energy, including the force of the announced blow-up; a variant with the shear-thinning sign of kinetic theory behaves in the same way. Both reproduce regular Navier--Stokes flows up to an error proportional to $\Wi_{\max}^2$, with a factor that depends on the flow and on the length of the time interval, and they alter the stresses of the announced profile only within about one relaxation time of its singular time. In a dyadic model and a supercritical Burgers equation whose uncorrected dynamics blow up, the corrected solutions follow the singular ones until less than one relaxation time before the singularity and then saturate at Weissenberg numbers of order one to ten, with resolution-independent peaks; in the Taylor--Green vortex the difference from the Navier--Stokes solution scales as $\tau^2$ with a coefficient of about $11$ in flow units, which amounts to about $10^{-15}$ for a centimetre-scale flow of air.






\appendix

\section{The viscosity function of a sheared dilute gas}\label{app:bgk}
We recall the classical solution of thermostatted uniform shear flow for the BGK model \citep{BGK1954} and for the Boltzmann gas of Maxwell molecules \citep{TruesdellMuncaster1980,GarzoSantos2003}, in the notation of \S\,\ref{sec:derivation}. In the flow $\boldsymbol u=(ay,0,0)$, with density and temperature kept uniform by a Gaussian thermostat $\boldsymbol F=-m\xi(\boldsymbol v-\boldsymbol u)$, the distribution function depends only on the peculiar velocity, and its pressure tensor $P_{ij}$, with $p=\frac13P_{kk}$, obeys
\begin{equation}\label{eq:bgk-P}
\partial_tP_{ij}+a(\delta_{ix}P_{jy}+\delta_{jx}P_{iy})+2\xi P_{ij}=-\tau_B^{-1}(P_{ij}-p\,\delta_{ij}),
\end{equation}
where $\tau_B$ is the BGK relaxation time; for Maxwell molecules the collisional production of $P_{ij}$ has exactly this form with $\tau_B=\eta_0/p$. The trace of \eqref{eq:bgk-P} shows that the temperature is constant if and only if $\xi=-aP_{xy}/(3p)$. In the steady state, with $\Wi=a\tau_B$ and $\alpha=\xi\tau_B$,
\begin{equation}\label{eq:bgk-sol}
\begin{gathered}
P_{yy}=P_{zz}=\frac{p}{1+2\alpha},\qquad P_{xy}=-\frac{\Wi\,p}{(1+2\alpha)^2},\qquad P_{xx}=\frac{1+6\alpha}{1+2\alpha}\,p,\\
3\alpha(1+2\alpha)^2=\Wi^2,
\end{gathered}
\end{equation}
the last relation being the thermostat condition, which has exactly one root with $1+2\alpha>0$. The shear stress $-P_{xy}=\eta a$ defines $\eta=p\tau_B/(1+2\alpha)^2$, with $\eta\to\eta_0=p\tau_B$ as $a\to0$; thus $\tau_M=\eta_0/p=\tau_B$ and $g_{\rm kin}=\eta/\eta_0=(1+2\alpha)^{-2}$, which is \eqref{eq:gkin}. Expanding $\alpha=\frac13\zeta-\frac49\zeta^2+\frac{28}{27}\zeta^3+\cdots$ in $\zeta=\Wi^2$ gives the series in \eqref{eq:gkin}.

\emph{Radius of convergence.} That this expansion converges in a disc of finite radius for Maxwell molecules, and diverges for hard spheres, was shown by \citet{SantosBreyDufty1986}. For the problem above the radius is $\frac29$ in $\zeta$. Indeed, $\alpha$ is the root, with $\alpha(0)=0$, of $F(\alpha)=\zeta$, $F(\alpha)=3\alpha(1+2\alpha)^2$, and by the implicit function theorem it can be continued analytically wherever $F'(\alpha)=3(1+2\alpha)(1+6\alpha)\neq0$. The only candidate singularities are therefore $\zeta=F(-\frac12)=0$, which is not on this branch because $F'(0)=3\neq0$, and $\zeta=F(-\frac16)=-\frac29$. Since the disc $\abs\zeta<\frac29$ is simply connected and contains no singular point of the branch, the monodromy theorem gives analyticity there. Along the negative real axis $F$ maps $(-\frac16,0)$ increasingly onto $(-\frac29,0)$, so the branch reaches $\alpha=-\frac16$ as $\zeta\downarrow-\frac29$, where $\alpha'(\zeta)=1/F'(\alpha)$ diverges; the radius is exactly $\frac29$, that is, $\Wi<\sqrt2/3\approx0.47$.

\emph{Normal stresses and flow curve.} The normal-stress ratio is $(P_{xx}-P_{yy})/\abs{P_{xy}}=6\alpha(1+2\alpha)/\Wi=2\Wi+O(\Wi^3)$. With $\Wi=\sqrt{3\alpha}\,(1+2\alpha)$ the reduced shear stress is $\abs{P_{xy}}/p=\sqrt{3\alpha}/(1+2\alpha)$, whose derivative with respect to $\alpha$ is proportional to $1-2\alpha$: the kinetic flow curve rises up to $\Wi=\sqrt6$ ($\alpha=\frac12$), where $\abs{P_{xy}}/p=\sqrt6/4$, and decreases beyond it (figure~\ref{fig:viscosity}\,$b$).

\section{Proofs of the new statements}\label{app:proofs}

Throughout this appendix $g\in\{g_1,g_2\}$, $\Ss_\tau(\Dm)=2\nu g(\zeta)\Dm$ with $\zeta=2\tau^2\abs{\Dm}^2$, and $\Sym$ denotes the symmetric $3\times3$ matrices. The constants are
\begin{equation}\label{eq:constants}
g_1:\ (m,\kappa_0,K_1)=(1,\,1,\,1),\qquad g_2:\ (m,\kappa_0,K_1)=\bigl(2,\,3-2\sqrt2,\,\tfrac43\bigr),
\end{equation}
and $r=2m+2$.

\subsection{Structure of the two stresses}\label{app:structure}
\begin{lemma}\label{lem:structure}
For $g\in\{g_1,g_2\}$, all $\zeta\ge0$ and all $\mathsfbi A,\mathsfbi B,\mathsfbi D\in\Sym$:
\begin{enumerate}
\item[(a)] $\min\{g(\zeta),\,g(\zeta)+2\zeta g'(\zeta)\}\ge\kappa_0(1+\zeta^m)$;
\item[(b)] $\abs{g(\zeta)-1}\le K_1\zeta(1+\zeta)^{m-1}$;
\item[(c)] $\bigl(\Ss_\tau(\mathsfbi A)-\Ss_\tau(\mathsfbi B)\bigr):(\mathsfbi A-\mathsfbi B)\ge2\nu\kappa_0\abs{\mathsfbi A-\mathsfbi B}^2$;
\item[(d)] $\Ss_\tau(\mathsfbi D):\mathsfbi D\ge2\nu\kappa_0\bigl(\abs{\mathsfbi D}^2+(2\tau^2)^m\abs{\mathsfbi D}^r\bigr)$.
\end{enumerate}
\end{lemma}

\begin{proof}
(a) For $g_1$, $g_1=1+\zeta$ and $g_1+2\zeta g_1'=1+3\zeta\ge1+\zeta$. For $g_2$, $g_2-\frac13(1+\zeta^2)=\frac23(1-\zeta)^2\ge0$ and $\kappa_0=3-2\sqrt2<\frac13$; and $q=g_2+2\zeta g_2'=1-4\zeta+5\zeta^2$ satisfies, using $(1+\sqrt2)(\sqrt2-1)=1$,
\[
q(\zeta)-\kappa_0(1+\zeta^2)=2(1+\sqrt2)\zeta^2-4\zeta+2(\sqrt2-1)=2(1+\sqrt2)\bigl(\zeta-(\sqrt2-1)\bigr)^2\ge0 .
\]
(b) $\abs{g_1-1}=\zeta$, and $\abs{g_2-1}=\zeta\abs{\zeta-\frac43}\le\zeta(\zeta+\frac43)\le\frac43\zeta(1+\zeta)$.

(c) The derivative of $\Ss_\tau$ is $\mathrm D\Ss_\tau(\mathsfbi D)[\mathsfbi X]=2\nu\bigl[g(\zeta)\mathsfbi X+4\tau^2g'(\zeta)(\mathsfbi D:\mathsfbi X)\mathsfbi D\bigr]$, so $\mathrm D\Ss_\tau(\mathsfbi D)[\mathsfbi X]:\mathsfbi X=2\nu[g\abs{\mathsfbi X}^2+4\tau^2g'(\mathsfbi D:\mathsfbi X)^2]$. If $g'\ge0$ this is at least $2\nu g\abs{\mathsfbi X}^2$; if $g'<0$, $(\mathsfbi D:\mathsfbi X)^2\le\abs{\mathsfbi D}^2\abs{\mathsfbi X}^2$ gives at least $2\nu(g+2\zeta g')\abs{\mathsfbi X}^2$. By (a), $\mathrm D\Ss_\tau(\mathsfbi D)[\mathsfbi X]:\mathsfbi X\ge2\nu\kappa_0\abs{\mathsfbi X}^2$ in both cases. With $\mathsfbi C(s)=\mathsfbi B+s(\mathsfbi A-\mathsfbi B)$, $\Ss_\tau(\mathsfbi A)-\Ss_\tau(\mathsfbi B)=\int_0^1\mathrm D\Ss_\tau(\mathsfbi C(s))[\mathsfbi A-\mathsfbi B]\dd s$; contracting with $\mathsfbi A-\mathsfbi B$ gives (c).

(d) $\Ss_\tau(\mathsfbi D):\mathsfbi D=2\nu g\abs{\mathsfbi D}^2\ge2\nu\kappa_0(1+\zeta^m)\abs{\mathsfbi D}^2$ by (a), and $\zeta^m\abs{\mathsfbi D}^2=(2\tau^2)^m\abs{\mathsfbi D}^r$.
\end{proof}

\subsection{Proof of proposition~\ref{thm:consistency}}\label{app:consistency}
Let $\boldsymbol w=\boldsymbol u_\tau-\boldsymbol u$, $\Dm_\tau=\Dm(\boldsymbol u_\tau)$ and $\Dm=\Dm(\boldsymbol u)$. By theorem~\ref{thm:main} and the assumptions on $\boldsymbol u$, $\boldsymbol w\in L^2(0,T;H^2)$ and $\partial_t\boldsymbol w\in L^2(0,T;L^2)$, so $t\mapsto\norm{\boldsymbol w}^2$ is absolutely continuous with $\frac{\dd}{\dd t}\frac12\norm{\boldsymbol w}^2=(\partial_t\boldsymbol w,\boldsymbol w)$. Subtracting the momentum equations of \eqref{eq:NS} and \eqref{eq:NSL} and taking the scalar product with the divergence-free field $\boldsymbol w$, the pressures drop out. Since $((\boldsymbol u_\tau\boldsymbol\cdot\boldsymbol\nabla)\boldsymbol w,\boldsymbol w)=0$, the convective terms give $((\boldsymbol w\boldsymbol\cdot\boldsymbol\nabla)\boldsymbol u,\boldsymbol w)=\int\boldsymbol w\boldsymbol\cdot\Dm\boldsymbol w\dd V$, and
\[
\tfrac12\frac{\dd}{\dd t}\norm{\boldsymbol w}^2+\bigl(\Ss_\tau(\Dm_\tau)-\Ss_\tau(\Dm),\Dm_\tau-\Dm\bigr)=-\int\boldsymbol w\boldsymbol\cdot\Dm\boldsymbol w\dd V-\bigl(\mathsfbi G,\Dm_\tau-\Dm\bigr),
\]
with $\mathsfbi G=\Ss_\tau(\Dm)-2\nu\Dm$.
By lemma~\ref{lem:structure}(c) the second term on the left is at least $2\nu\kappa_0\norm{\Dm_\tau-\Dm}^2$; the first term on the right is at most $M\norm{\boldsymbol w}^2$; and $\abs{(\mathsfbi G,\Dm_\tau-\Dm)}\le\nu\kappa_0\norm{\Dm_\tau-\Dm}^2+\norm{\mathsfbi G}^2/(4\nu\kappa_0)$. Hence
\[
\frac{\dd}{\dd t}\norm{\boldsymbol w}^2\le2M\norm{\boldsymbol w}^2+\frac{1}{2\nu\kappa_0}\norm{\mathsfbi G}^2 .
\]
With $\zeta_u=2\tau^2\abs{\Dm}^2\le2\tau^2M^2$, lemma~\ref{lem:structure}(b) gives $\abs{\mathsfbi G}=2\nu\abs{g(\zeta_u)-1}\abs{\Dm}\le4\nu K_1\tau^2(1+2\tau^2M^2)^{m-1}M^2\abs{\Dm}$. Multiplying by $e^{-2Mt}$, integrating with $\boldsymbol w(0)=\boldsymbol 0$, and using the Navier--Stokes energy inequality $2\nu\int_0^T\norm{\Dm}^2\dd t\le E_T$,
\begin{align*}
\norm{\boldsymbol w(t)}^2&\le\frac{8\nu K_1^2}{\kappa_0}(1+2\tau^2M^2)^{2(m-1)}\tau^4M^4e^{2MT}\,\frac{E_T}{2\nu}\\
&=\frac{4K_1^2}{\kappa_0}(1+2\tau^2M^2)^{2(m-1)}(\tau M)^4E_T\,e^{2MT},
\end{align*}
which is \eqref{eq:consistency} with $C_g=2K_1/\sqrt{\kappa_0}$. If $M$ in $\abs{\int\boldsymbol w\boldsymbol\cdot\Dm\boldsymbol w\dd V}\le\max_{\boldsymbol x}\abs{\Dm(\boldsymbol x,t)}\,\norm{\boldsymbol w}^2$ is kept as a function of time, the same steps give the time-dependent form quoted in \S\,\ref{sec:consistency}.\hfill$\square$

\subsection{Proof of proposition~\ref{prop:limit}}\label{app:limit}
Write $\boldsymbol u_k=\boldsymbol u_{\tau_k}$, $\Dm_k=\Dm(\boldsymbol u_k)$ and $\zeta_k=2\tau_k^2\abs{\Dm_k}^2$, and let $K=\norm{\boldsymbol u_0}+\int_0^T\norm{\boldsymbol f}$ and $E=\frac12\norm{\boldsymbol u_0}^2+K\int_0^T\norm{\boldsymbol f}$; the mollified data satisfy $\norm{e^{\tau\nabla^2}\boldsymbol u_0}\le\norm{\boldsymbol u_0}$.

\emph{Uniform bounds.} The energy equality of the solutions of theorem~\ref{thm:main},
\begin{equation}\label{eq:energy-equality}
\tfrac12\norm{\boldsymbol u_\tau(t)}^2+\int_0^t\bigl(\Ss_\tau(\Dm_\tau),\Dm_\tau\bigr)\dd s=\tfrac12\norm{\boldsymbol u_\tau(0)}^2+\int_0^t(\boldsymbol f,\boldsymbol u_\tau)\dd s,
\end{equation}
gives $\norm{\boldsymbol u_\tau(t)}\le K$, and with lemma~\ref{lem:structure}(d)
\begin{equation}\label{eq:uniform}
\int_0^T\!\!\int\abs{\Dm_\tau}^2\le E_1:=\frac{E}{2\nu\kappa_0},\qquad\int_0^T\!\!\int\abs{\Dm_\tau}^r\le E_1(2\tau^2)^{-m}.
\end{equation}

\emph{The extra stress vanishes in $L^1$.} By lemma~\ref{lem:structure}(b) and $(1+\zeta)^{m-1}\le2^{m-1}(1+\zeta^{m-1})$, the extra stress $\Ss'_\tau=\Ss_\tau(\Dm)-2\nu\Dm$ satisfies $\abs{\Ss'_\tau}\le2^m\nu K_1\bigl(2\tau^2\abs{\Dm}^3+(2\tau^2)^m\abs{\Dm}^{2m+1}\bigr)$. For $j\in\{1,m\}$ let $\theta_j=(2j-1)/(2m)$; H\"older's inequality between the two bounds \eqref{eq:uniform} gives $(2\tau^2)^j\int_0^T\!\int\abs{\Dm_\tau}^{2j+1}\le E_1(2\tau^2)^{j-m\theta_j}=\sqrt2\,E_1\tau$, so $\norm{\Ss'_\tau(\Dm_\tau)}_{L^1}\le2^{m+1}\sqrt2\,\nu K_1E_1\,\tau$; for $g_1$ the direct computation \eqref{eq:extra-L1} gives the smaller constant $\sqrt2\,E$.

\emph{Compactness.} With these bounds, the classical argument \citep{Lions1969,Robinson2016} yields a sequence $\tau_k\to0$ and a weak solution $\boldsymbol u$ of \eqref{eq:NS} such that $\boldsymbol u_k\rightharpoonup\boldsymbol u$ in $L^2(0,T;H^1)$ and $\boldsymbol u_k(t)\rightharpoonup\boldsymbol u(t)$ in $L^2$ for almost every $t$; the extra stress drops out of the limit equation because it tends to zero in $L^1$ and the test functions have bounded gradients.

\emph{Energy inequality.} Fix $t$ and $\eta\in(0,1]$ with $c_m\eta<1$, $c_m=2^{m-1}K_1$, and let $\chi_k$ be the indicator function of $A_k=\{(\boldsymbol x,s):s<t,\ \zeta_k\le\eta\}$. On $A_k$, lemma~\ref{lem:structure}(b) gives $g(\zeta_k)\ge1-c_m\eta$, and $g>0$ everywhere, so \eqref{eq:energy-equality} gives
\begin{equation}\label{eq:energy-k}
\tfrac12\norm{\boldsymbol u_k(t)}^2+2\nu(1-c_m\eta)\int_0^t\!\!\int\chi_k\abs{\Dm_k}^2\le\tfrac12\norm{\boldsymbol u_0}^2+\int_0^t(\boldsymbol f,\boldsymbol u_k)\dd s .
\end{equation}
Outside $A_k$, $\abs{\Dm_k}>(\eta/2\tau_k^2)^{1/2}$, so $\abs{\Dm_k}\le(2\tau_k^2/\eta)^{(r-1)/2}\abs{\Dm_k}^r$ and, by \eqref{eq:uniform},
\[
\int_0^t\!\!\int(1-\chi_k)\abs{\Dm_k}\le\Bigl(\frac{2\tau_k^2}{\eta}\Bigr)^{m+\frac12}E_1(2\tau_k^2)^{-m}=\sqrt2\,E_1\,\eta^{-m-\frac12}\,\tau_k\longrightarrow0 .
\]
The fields $\chi_k\Dm_k$ are bounded in $L^2$; if $\mathsfbi X$ is a weak limit of a subsequence, then for every smooth compactly supported $\boldsymbol\varphi$, $\int\!\!\int\mathsfbi X:\boldsymbol\varphi=\lim\int\!\!\int(\Dm_k-(1-\chi_k)\Dm_k):\boldsymbol\varphi=\int\!\!\int\Dm(\boldsymbol u):\boldsymbol\varphi$, because $\Dm_k\rightharpoonup\Dm(\boldsymbol u)$ in $L^2$ and the second term is at most $\max\abs{\boldsymbol\varphi}\int\!\!\int(1-\chi_k)\abs{\Dm_k}\to0$. Hence $\chi_k\Dm_k\rightharpoonup\Dm(\boldsymbol u)$, and $\int_0^t\norm{\Dm(\boldsymbol u)}^2\le\liminf\int_0^t\!\int\chi_k\abs{\Dm_k}^2$. For almost every $t$ also $\norm{\boldsymbol u(t)}\le\liminf\norm{\boldsymbol u_k(t)}$, and $\int_0^t(\boldsymbol f,\boldsymbol u_k)\to\int_0^t(\boldsymbol f,\boldsymbol u)$. The lower limit of \eqref{eq:energy-k} and $\eta\to0$ give the energy inequality for almost every $t$, and weak continuity of $\boldsymbol u$ in $L^2$ extends it to every $t$.\hfill$\square$

\subsection{Strain of the announced profile}\label{app:profile}
\begin{proposition}\label{prop:profile}
Let $\boldsymbol u$ be of the form \eqref{eq:profile}, let $K$ be a compact subset of $\{(R,Z):R\ge0,\ \abs Z<1\}$, and suppose that the profiles $U^\theta,U^z,U^r$ are continuously differentiable on $K$ and that $U^\theta/\sqrt R$ and $U^r/\sqrt R$ are bounded on $K$. Then, at the points where $(R,Z)\in K$, with constants in the $O$-terms that depend only on $K$, $\delta$ and the profiles,
\[
D_{r\theta}=\tfrac12\lambda^{-2-\delta}\mathcal S^\theta,\qquad D_{rz}=\tfrac12\lambda^{-2-\delta}\mathcal S^z+O(\lambda^{-2+\delta}),
\]
the other cylindrical components of $\Dm$ are $O(\lambda^{-2})$, and \eqref{eq:zeta-profile} holds, with $\zeta\ge\tau^2\lambda^{-4-2\delta}(\mathcal S^\theta)^2$ everywhere on that set.
\end{proposition}

\begin{proof}
For an axisymmetric field the cylindrical components of the rate of strain are
\begin{gather*}
D_{rr}=\partial_ru^r,\qquad D_{\theta\theta}=\frac{u^r}{r},\qquad D_{zz}=\partial_zu^z,\\
D_{r\theta}=\tfrac12\Bigl(\partial_ru^\theta-\frac{u^\theta}{r}\Bigr),\qquad D_{rz}=\tfrac12(\partial_zu^r+\partial_ru^z),\qquad D_{\theta z}=\tfrac12\partial_zu^\theta ,
\end{gather*}
and $\abs{\Dm}^2=D_{rr}^2+D_{\theta\theta}^2+D_{zz}^2+2(D_{r\theta}^2+D_{rz}^2+D_{\theta z}^2)$. By \citet[Lemma~2.1]{LeiRen2026}, for a smooth profile $G(R,Z)$ and $\beta\in\R$,
\[
\partial_r(\lambda^\beta G)=\sqrt{2R}\,\lambda^{\beta-1}\partial_RG,\qquad \partial_z(\lambda^\beta G)=\frac{\lambda^{\beta-1+\delta}}{L}\bigl(\beta ZG+d\,\partial_ZG-2ZR\,\partial_RG\bigr).
\]
Using $r=\lambda\sqrt{2R}$: $\partial_ru^\theta-u^\theta/r=\lambda^{-2-\delta}\bigl(\sqrt{2R}\partial_RU^\theta-U^\theta/\sqrt{2R}\bigr)=\lambda^{-2-\delta}\mathcal S^\theta$; $\partial_ru^z=\lambda^{-2-\delta}\mathcal S^z$; $\partial_zu^r=O(\lambda^{-2+\delta})$ (case $\beta=-1$); $D_{rr}=\lambda^{-2}\sqrt{2R}\,\partial_RU^r$ and $D_{\theta\theta}=\lambda^{-2}U^r/\sqrt{2R}$ are $O(\lambda^{-2})$; and $D_{zz}$, $D_{\theta z}$ are $O(\lambda^{-2})$ (case $\beta=-1-\delta$). Every bracket $\beta ZG+d\,\partial_ZG-2ZR\,\partial_RG$ is bounded on $K$, because $R$, $\abs Z$, $G$ and the first derivatives of $G$ are bounded there and $L=1-\delta Z^2\ge1-\delta$. Inserting these expressions in $\abs{\Dm}^2$ gives \eqref{eq:zeta-profile}; the lower bound uses $\abs{\Dm}^2\ge2D_{r\theta}^2$, and on $z=0$, $\lambda^2=1-t$.
\end{proof}

\subsection{The dyadic model}\label{app:dyadic}
\begin{proposition}\label{prop:dyadic}
Let $g\in\{g_1,g_2\}$, $\tau>0$ and $N\ge2$. For every initial datum the solution of \eqref{eq:dyadic} exists for all $t\ge0$ and satisfies, for every $t\ge0$,
\begin{gather*}
\sum_{n=0}^{N-1}u_n(t)^2\le\sum_{n=0}^{N-1}u_n(0)^2,\\
S(t)\le\max\bigl\{S(0),S_\sharp\bigr\},\qquad S_\sharp=\Bigl(\frac{\lambda^2-1}{\nu\kappa_0\tau^{2m}}\Bigr)^{1/(2m-1)},
\end{gather*}
with the constants \eqref{eq:constants}; for $g_1$, $S_\sharp=(\lambda^2-1)/(\nu\tau^2)$. The bound does not depend on $N$.
\end{proposition}

\begin{proof}
The right-hand side of \eqref{eq:dyadic} is a locally Lipschitz function of $(u_0,\dots,u_{N-1})$, so there is a unique solution on a maximal interval, which is global if the solution stays bounded. For weights $w_n$ let $T_w=\sum_nw_nu_n\bigl(\lambda^nu_{n-1}^2-\lambda^{n+1}u_nu_{n+1}\bigr)$, with $u_{-1}=u_N=0$. Shifting the index in the first sum,
\[
T_w=\sum_{k=0}^{N-2}\bigl(w_{k+1}\lambda^{k+1}-w_k\lambda^{k+1}\bigr)u_k^2u_{k+1};
\]
thus $T_1=0$ and $T_{\lambda^{2n}}=(\lambda^3-\lambda)\sum_k\lambda^{3k}u_k^2u_{k+1}$.

\emph{Energy.} Multiplying \eqref{eq:dyadic} by $u_n$ and summing,
\[
\frac12\frac{\dd}{\dd t}\sum_nu_n^2=-\nu g(\tau^2S^2)\sum_n\lambda^{2\beta n}u_n^2+T_1\le0,
\]
because $g>0$. Hence the solution is bounded and global.

\emph{Strain.} Multiplying \eqref{eq:dyadic} by $\lambda^{2n}u_n$ and summing,
\[
\frac12\frac{\dd}{\dd t}S^2=-\nu g(\tau^2S^2)\sum_n\lambda^{(2+2\beta)n}u_n^2+(\lambda^3-\lambda)\sum_{k=0}^{N-2}\lambda^{3k}u_k^2u_{k+1}.
\]
Since $\lambda^{2\beta n}\ge1$ the first sum is at least $S^2$, and $g(\tau^2S^2)\ge\kappa_0(1+\tau^{2m}S^{2m})$ by lemma~\ref{lem:structure}(a). In the transfer term, $\lambda^{3k}u_k^2\abs{u_{k+1}}=(\lambda^ku_k)^2\lambda^{-1}\lambda^{k+1}\abs{u_{k+1}}\le\lambda^{-1}S(\lambda^ku_k)^2$, and the sum is at most $\lambda^{-1}S^3$. Therefore
\[
\frac12\frac{\dd}{\dd t}S^2\le-\nu\kappa_0\bigl(1+\tau^{2m}S^{2m}\bigr)S^2+(\lambda^2-1)S^3\le S^3\bigl[(\lambda^2-1)-\nu\kappa_0\tau^{2m}S^{2m-1}\bigr],
\]
whose bracket is negative whenever $S>S_\sharp$. If $S(t_1)>B=\max\{S(0),S_\sharp\}$ for some $t_1$, let $t_0=\sup\{t\le t_1:S(t)\le B\}$; then $S>B$ on $(t_0,t_1]$, so $S^2$ decreases there and $S(t_1)<S(t_0)=B$, a contradiction.
\end{proof}

\subsection{The fractal Burgers equation}\label{app:burgers}
\begin{proposition}\label{prop:burgers}
Let $0<s\le2$, $\nu,\tau>0$, $K\ge1$, let $P_K$ be the $L^2$-orthogonal projection onto the trigonometric polynomials of degree at most $K$ on the circle $\T$ of length $2\pi$, let $u_0\in H^1(\T)$ be real-valued, and let $u_K$ solve
\[
\partial_tu_K=-\nu\Lambda^su_K+P_K\bigl[-u_K\,\partial_xu_K+\nu\tau^2\,\partial_x\bigl((\partial_xu_K)^3\bigr)\bigr],\qquad u_K(0)=P_Ku_0 .
\]
Then $u_K$ exists for all $t\ge0$, and with $B(t)=\norm{\partial_xu_0}+\bigl(t/(8\nu\tau^2)\bigr)^{1/2}\norm{u_0}$, where $\norm\cdot$ is the norm of $L^2(\T)$,
\begin{enumerate}
\item[(i)] $\norm{u_K(t)}^2+2\nu\int_0^t\norm{\Lambda^{s/2}u_K}^2+2\nu\tau^2\int_0^t\norm{\partial_xu_K}_{L^4}^4=\norm{P_Ku_0}^2$;
\item[(ii)] $\norm{\partial_xu_K(t)}\le B(t)$;
\item[(iii)] $\int_0^t\norm{\partial_xu_K}_{L^\infty}^4\le\dfrac{tB(t)^4}{2\pi^2}+\dfrac{8\pi B(t)^2}{\nu\tau^2}$.
\end{enumerate}
\end{proposition}

\begin{proof}
The equation is an ordinary differential equation with polynomial right-hand side on the finite-dimensional space of real trigonometric polynomials of degree at most $K$, so it has a unique solution on a maximal interval, which is global once (i) is shown. All integrations by parts on $\T$ are without boundary terms; $P_K$ is self-adjoint, commutes with $\partial_x$ and $\Lambda^s$, and is the identity on that space.

(i) Pair the equation with $u_K$ and use $(u_K\partial_xu_K,u_K)=\frac13\int\partial_x(u_K^3)=0$, $(\partial_x((\partial_xu_K)^3),u_K)=-\int(\partial_xu_K)^4$ and $(\Lambda^su_K,u_K)=\norm{\Lambda^{s/2}u_K}^2$; then integrate in time.

(ii) Write $v=\partial_xu_K$ and pair with $-\partial_x^2u_K$. Since $(\Lambda^su_K,-\partial_x^2u_K)=\norm{\Lambda^{s/2}v}^2$, $(-u_K\partial_xu_K,-\partial_xv)=\frac12\int u_K\partial_x(v^2)=-\frac12\int v^3$ and $(\partial_x(v^3),-\partial_xv)=-3\int v^2(\partial_xv)^2$,
\begin{equation}\label{eq:burgers-H1}
\frac12\frac{\dd}{\dd t}\norm{v}^2+\nu\norm{\Lambda^{s/2}v}^2+3\nu\tau^2\int v^2(\partial_xv)^2=-\frac12\int v^3\le\frac12\norm{v}_{L^4}^2\norm{v}.
\end{equation}
For $\epsilon>0$, $y_\epsilon=(\norm v^2+\epsilon^2)^{1/2}$ satisfies $\frac{\dd}{\dd t}y_\epsilon\le\frac12\norm v_{L^4}^2$. Integrating, using the Cauchy--Schwarz inequality in time and (i), and letting $\epsilon\to0$, $\norm{v(t)}\le\norm{\partial_xu_0}+\frac12t^{1/2}\bigl(\norm{u_0}^2/(2\nu\tau^2)\bigr)^{1/2}=B(t)$.

(iii) Integrating \eqref{eq:burgers-H1} in time and using (ii),
\begin{align*}
3\nu\tau^2\int_0^t\!\!\int v^2(\partial_xv)^2&\le\frac12\norm{\partial_xu_0}^2+\frac12B(t)\int_0^t\norm v_{L^4}^2\\
&\le\frac12B(t)^2+B(t)\Bigl(\frac{t}{8\nu\tau^2}\Bigr)^{1/2}\norm{u_0}\le\frac32B(t)^2 .
\end{align*}
With $w=v^2$, $\int(\partial_xw)^2=4\int v^2(\partial_xv)^2$, so $\int_0^t\norm{\partial_xw}^2\le2B(t)^2/(\nu\tau^2)$. Averaging $w(x)=w(y)+\int_y^x\partial_xw$ over $y$ gives $\norm{w}_{L^\infty}\le\frac{1}{2\pi}\norm v^2+(2\pi)^{1/2}\norm{\partial_xw}$, hence $\norm v_{L^\infty}^4\le\frac{2}{4\pi^2}\norm v^4+4\pi\norm{\partial_xw}^2$, and integrating in time with (ii) gives (iii).
\end{proof}

\section{Numerical methods}\label{app:methods}
The dyadic system \eqref{eq:dyadic} is stiff, with dissipation rates up to $2^{27.5}$; it was integrated with the fifth-order implicit Radau method with exact Jacobian (SciPy; \citealt{Virtanen2020}) at relative tolerance $10^{-11}$, and the peaks of $S$ were located on the dense-output interpolant and confirmed by recomputation with limited step size. The blow-up time $T^*$ is the time at which $S$ of the $64$-shell uncorrected computation reaches $10^{14}$. The Burgers equation \eqref{eq:burgers} and the Taylor--Green computations use Fourier pseudo-spectral discretisations with the $2/3$ dealiasing rule and fourth-order integrating-factor Runge--Kutta time stepping, with the linear dissipation integrated exactly; the time step of the Burgers computations is limited by the advective and the strain-activated diffusive stability conditions, and that of the Taylor--Green computations is fixed at $0.02$ (halving it changes $C(10)$ by $10^{-6}$, relatively). In the Taylor--Green computations the nonlinear term is evaluated in rotational form, the pressure eliminated by projection, and the extra stress formed in physical space from the six components of $\Dm$. The Navier--Stokes and NSL solutions are advanced in lockstep from the same initial data, so that $d_\tau$ measures the difference between models with a common discretisation; $d_\tau/\tau^2$ agrees for $\tau=10^{-3}$ and $10^{-4}$ to four digits, so roundoff does not affect it.

\IfFileExists{jfm.bst}{\bibliographystyle{jfm}}{\bibliographystyle{plainnat}}
\bibliography{JFM_NSL_v2}

@article{Alibaud2007,
  author  = {Alibaud, N. and Droniou, J. and Vovelle, J.},
  title   = {Occurrence and non-appearance of shocks in fractal {B}urgers equations},
  journal = {J. Hyperbolic Differ. Equ.},
  volume  = {4},
  pages   = {479--499},
  year    = {2007}
}

@article{BeiraoDaVeiga2009,
  author  = {Beir{\~a}o da Veiga, H.},
  title   = {On the {L}adyzhenskaya--{S}magorinsky turbulence model of the {N}avier--{S}tokes equations in smooth domains. {T}he regularity problem},
  journal = {J. Eur. Math. Soc.},
  volume  = {11},
  pages   = {127--167},
  year    = {2009}
}

@article{BGK1954,
  author  = {Bhatnagar, P. L. and Gross, E. P. and Krook, M.},
  title   = {A model for collision processes in gases. {I}. {S}mall amplitude processes in charged and neutral one-component systems},
  journal = {Phys. Rev.},
  volume  = {94},
  pages   = {511--525},
  year    = {1954}
}

@article{Brachet1983,
  author  = {Brachet, M. E. and Meiron, D. I. and Orszag, S. A. and Nickel, B. G. and Morf, R. H. and Frisch, U.},
  title   = {Small-scale structure of the {T}aylor--{G}reen vortex},
  journal = {J. Fluid Mech.},
  volume  = {130},
  pages   = {411--452},
  year    = {1983}
}

@article{Bulicek2010,
  author  = {Bul{\'\i}{\v c}ek, M. and Ettwein, F. and Kaplick{\'y}, P. and Pra{\v z}{\'a}k, D.},
  title   = {On uniqueness and time regularity of flows of power-law like non-{N}ewtonian fluids},
  journal = {Math. Methods Appl. Sci.},
  volume  = {33},
  pages   = {1995--2010},
  year    = {2010}
}

@article{Cao2006,
  author  = {Cao, Y. and Lunasin, E. M. and Titi, E. S.},
  title   = {Global well-posedness of the three-dimensional viscous and inviscid simplified {B}ardina turbulence models},
  journal = {Commun. Math. Sci.},
  volume  = {4},
  pages   = {823--848},
  year    = {2006}
}

@article{Cheskidov2008,
  author  = {Cheskidov, A.},
  title   = {Blow-up in finite time for the dyadic model of the {N}avier--{S}tokes equations},
  journal = {Trans. Amer. Math. Soc.},
  volume  = {360},
  pages   = {5101--5120},
  year    = {2008}
}

@misc{Cordoba2024,
  author       = {C{\'o}rdoba, D. and Mart{\'\i}nez-Zoroa, L. and Zheng, F.},
  title        = {Finite time blow-up for the hypodissipative {N}avier {S}tokes equations with a force in ${L}^1_t{C}^{1,\epsilon}_x\cap {L}^\infty_t{L}^2_x$},
  howpublished = {arXiv:2407.06776},
  year         = {2024}
}

@article{Diening2014,
  author  = {Diening, L. and Kaplick{\'y}, P. and Schwarzacher, S.},
  title   = {Campanato estimates for the generalized {S}tokes system},
  journal = {Ann. Mat. Pura Appl.},
  volume  = {193},
  pages   = {1779--1794},
  year    = {2014}
}

@article{Dong2009,
  author  = {Dong, H. and Du, D. and Li, D.},
  title   = {Finite time singularities and global well-posedness for fractal {B}urgers equations},
  journal = {Indiana Univ. Math. J.},
  volume  = {58},
  pages   = {807--821},
  year    = {2009}
}

@incollection{Fefferman2006,
  author    = {Fefferman, C. L.},
  title     = {Existence and smoothness of the {N}avier--{S}tokes equation},
  booktitle = {The Millennium Prize Problems},
  editor    = {Carlson, J. and Jaffe, A. and Wiles, A.},
  publisher = {Clay Mathematics Institute},
  pages     = {57--67},
  year      = {2006}
}

@article{Foias2002,
  author  = {Foias, C. and Holm, D. D. and Titi, E. S.},
  title   = {The three dimensional viscous {C}amassa--{H}olm equations, and their relation to the {N}avier--{S}tokes equations and turbulence theory},
  journal = {J. Dynam. Differential Equations},
  volume  = {14},
  pages   = {1--35},
  year    = {2002}
}

@book{GarzoSantos2003,
  author    = {Garz{\'o}, V. and Santos, A.},
  title     = {Kinetic Theory of Gases in Shear Flows: Nonlinear Transport},
  publisher = {Kluwer},
  year      = {2003}
}

@book{HansenMcDonald2013,
  author    = {Hansen, J.-P. and McDonald, I. R.},
  title     = {Theory of Simple Liquids},
  edition   = {4th},
  publisher = {Academic Press},
  year      = {2013}
}

@article{Kaplicky1999,
  author  = {Kaplick{\'y}, P. and M{\'a}lek, J. and Star{\'a}, J.},
  title   = {${C}^{1,\alpha}$-solutions to a class of nonlinear fluids in two dimensions---stationary {D}irichlet problem},
  journal = {Zap. Nauchn. Sem. POMI},
  volume  = {259},
  pages   = {89--121},
  year    = {1999}
}

@article{KatzPavlovic2005,
  author  = {Katz, N. H. and Pavlovi{\'c}, N.},
  title   = {Finite time blow-up for a dyadic model of the {E}uler equations},
  journal = {Trans. Amer. Math. Soc.},
  volume  = {357},
  pages   = {695--708},
  year    = {2005}
}

@article{Kiselev2008,
  author  = {Kiselev, A. and Nazarov, F. and Shterenberg, R.},
  title   = {Blow up and regularity for fractal {B}urgers equation},
  journal = {Dyn. Partial Differ. Equ.},
  volume  = {5},
  pages   = {211--240},
  year    = {2008}
}

@article{Kozono2000,
  author  = {Kozono, H. and Taniuchi, Y.},
  title   = {Bilinear estimates in {BMO} and the {N}avier--{S}tokes equations},
  journal = {Math. Z.},
  volume  = {235},
  pages   = {173--194},
  year    = {2000}
}

@article{Ladyzhenskaya1967,
  author  = {Ladyzhenskaya, O. A.},
  title   = {New equations for the description of motion of viscous incompressible fluids and solvability in the large of boundary value problems for them},
  journal = {Proc. Steklov Inst. Math.},
  volume  = {102},
  pages   = {95--118},
  year    = {1967}
}

@book{Ladyzhenskaya1969,
  author    = {Ladyzhenskaya, O. A.},
  title     = {The Mathematical Theory of Viscous Incompressible Flow},
  edition   = {2nd},
  publisher = {Gordon and Breach},
  year      = {1969}
}

@misc{LeiRen2026,
  author       = {Lei, Z. and Ren, X.},
  title        = {Finite-time blowup for {N}avier--{S}tokes with smooth forcing, {P}art {I}: construction of self-similar solutions with admissible stress and flat remainder},
  howpublished = {arXiv:2609.35406},
  year         = {2026}
}

@article{Leray1934,
  author  = {Leray, J.},
  title   = {Sur le mouvement d'un liquide visqueux emplissant l'espace},
  journal = {Acta Math.},
  volume  = {63},
  pages   = {193--248},
  year    = {1934}
}

@book{Lions1969,
  author    = {Lions, J.-L.},
  title     = {Quelques m{\'e}thodes de r{\'e}solution des probl{\`e}mes aux limites non lin{\'e}aires},
  publisher = {Dunod},
  year      = {1969}
}

@book{Malek1996,
  author    = {M{\'a}lek, J. and Ne{\v c}as, J. and Rokyta, M. and R{\r u}{\v z}i{\v c}ka, M.},
  title     = {Weak and Measure-valued Solutions to Evolutionary {PDE}s},
  publisher = {Chapman \& Hall},
  year      = {1996}
}

@article{NecasSilhavy1991,
  author  = {Ne{\v c}as, J. and {\v S}ilhav{\'y}, M.},
  title   = {Multipolar viscous fluids},
  journal = {Quart. Appl. Math.},
  volume  = {49},
  pages   = {247--265},
  year    = {1991}
}

@misc{OpenAI2026,
  author       = {{OpenAI}},
  title        = {On the {N}avier--{S}tokes {M}illennium {P}rize {P}roblem},
  howpublished = {Announcement of 8 September 2026, \url{https://openai.com/index/navier-stokes-solution/}},
  year         = {2026}
}

@article{RajagopalSrinivasa2004,
  author  = {Rajagopal, K. R. and Srinivasa, A. R.},
  title   = {On thermomechanical restrictions of continua},
  journal = {Proc. R. Soc. Lond. A},
  volume  = {460},
  pages   = {631--651},
  year    = {2004}
}

@article{RivlinEricksen1955,
  author  = {Rivlin, R. S. and Ericksen, J. L.},
  title   = {Stress-deformation relations for isotropic materials},
  journal = {J. Rational Mech. Anal.},
  volume  = {4},
  pages   = {323--425},
  year    = {1955}
}

@book{Robinson2016,
  author    = {Robinson, J. C. and Rodrigo, J. L. and Sadowski, W.},
  title     = {The Three-Dimensional {N}avier--{S}tokes Equations: Classical Theory},
  publisher = {Cambridge University Press},
  year      = {2016}
}

@article{Smagorinsky1963,
  author  = {Smagorinsky, J.},
  title   = {General circulation experiments with the primitive equations. {I}. {T}he basic experiment},
  journal = {Mon. Weath. Rev.},
  volume  = {91},
  pages   = {99--164},
  year    = {1963}
}

@article{Tao2016,
  author  = {Tao, T.},
  title   = {Finite time blowup for an averaged three-dimensional {N}avier--{S}tokes equation},
  journal = {J. Amer. Math. Soc.},
  volume  = {29},
  pages   = {601--674},
  year    = {2016}
}

@article{TaylorGreen1937,
  author  = {Taylor, G. I. and Green, A. E.},
  title   = {Mechanism of the production of small eddies from large ones},
  journal = {Proc. R. Soc. Lond. A},
  volume  = {158},
  pages   = {499--521},
  year    = {1937}
}

@book{TruesdellMuncaster1980,
  author    = {Truesdell, C. and Muncaster, R. G.},
  title     = {Fundamentals of {M}axwell's Kinetic Theory of a Simple Monatomic Gas},
  publisher = {Academic Press},
  year      = {1980}
}

@book{TruesdellNoll2004,
  author    = {Truesdell, C. and Noll, W.},
  title     = {The Non-Linear Field Theories of Mechanics},
  edition   = {3rd},
  publisher = {Springer},
  year      = {2004}
}

@article{Virtanen2020,
  author  = {Virtanen, P. and others},
  title   = {{SciPy} 1.0: fundamental algorithms for scientific computing in {P}ython},
  journal = {Nat. Methods},
  volume  = {17},
  pages   = {261--272},
  year    = {2020}
}

@book{Stein1970,
  author    = {Stein, E. M.},
  title     = {Singular Integrals and Differentiability Properties of Functions},
  publisher = {Princeton University Press},
  year      = {1970}
}

@article{SantosBreyDufty1986,
  author  = {Santos, A. and Brey, J. J. and Dufty, J. W.},
  title   = {Divergence of the {C}hapman--{E}nskog expansion},
  journal = {Phys. Rev. Lett.},
  volume  = {56},
  pages   = {1571--1574},
  year    = {1986}
}

@article{Bandak2022,
  author  = {Bandak, D. and Goldenfeld, N. and Mailybaev, A. A. and Eyink, G.},
  title   = {Dissipation-range fluid turbulence and thermal noise},
  journal = {Phys. Rev. E},
  volume  = {105},
  pages   = {065113},
  year    = {2022}
}

@article{DuGunzburger1991,
  author  = {Du, Q. and Gunzburger, M. D.},
  title   = {Analysis of a {L}adyzhenskaya model for incompressible viscous flow},
  journal = {J. Math. Anal. Appl.},
  volume  = {155},
  pages   = {21--45},
  year    = {1991}
}

\end{document}